\documentclass[a4paper,11pt]{article}
\usepackage{jheppub}
\makeatletter
\renewcommand{\@fpheader}{}
\makeatother
\usepackage[T1]{fontenc}
\usepackage{booktabs,microtype}
\usepackage{orcidlink}
\usepackage{placeins}
\graphicspath{{./Figs}}
\hypersetup{bookmarksdepth=3}
\AddToHook{cmd/thebibliography/after}{\setlength{\itemsep}{3.5pt plus 0.2pt minus 0.2pt}}
\newcommand{\dd}{\mathrm{d}}
\newcommand{\ii}{\mathrm{i}}

\title{Geodesic folds, bounce times and real-time zeros of holographic thermal correlators}
\author[a,b,c]{Bum-Hoon Lee\,\orcidlink{0009-0008-3322-2087},}
\author[d]{Hocheol Lee\,\orcidlink{0000-0002-4420-5898},}
\author[a]{and Somyadip Thakur\,\orcidlink{0000-0003-2376-5906}}

\affiliation[a]{Center for Quantum Spacetime, Sogang University,
  Seoul 04107, Republic of Korea}
\affiliation[b]{Department of Physics, Sogang University,
  Seoul 04107, Republic of Korea}
\affiliation[c]{Department of Physics, Shanghai University,\\
  99 Shangda Road, Baoshan District, Shanghai 200444, China}
\affiliation[d]{Department of Physics, Dongguk University,
  Seoul 04620, Republic of Korea}

\emailAdd{bhl@sogang.ac.kr}
\emailAdd{insaying@dongguk.edu}
\emailAdd{smydp3thkr@gmail.com}

\abstract{
    A two-sided thermal correlator can change sign twice while a real bouncing geodesic still connects the insertions. We demonstrate this for a heavy scalar in a five-dimensional Einstein--axion black brane. For axion strength $0<a<1$, two other real geodesics merge behind the horizon where the return time reaches a maximum as a function of geodesic energy. As the boundary time increases past the fold, the two geodesics continue as a complex conjugate pair. In the reduced geodesic integral, the thermal contour gives both complex saddles equal weight and excludes the real bounce. Their interference produces an Airy profile. As the probe mass $m$ increases, the first zero approaches the fold time. The spacing between the first two zeros scales as $m^{-2/3}$, with a coefficient set by the curvature of the return time at the fold. For fixed $0<a\leq 2/3$, we derive this spacing law and its first two corrections directly from the scalar wave equation. At $a=1$, where the fold disappears, we prove that the correlator at coincident spatial points remains positive for all finite real times and all scalar operator dimensions $\Delta>2$.
}

\keywords{AdS-CFT Correspondence, Thermal Field Theory, Black Holes, Spacetime Singularities}
\hypersetup{
    pdftitle={Geodesic folds and real-time zeros of a holographic thermal correlator},
    pdfauthor={Bum-Hoon Lee, Hocheol Lee, Somyadip Thakur}
}
\begin{document}
\maketitle
\raggedbottom
\setlength{\abovedisplayskip}{8.5pt plus 2pt minus 4pt}
\setlength{\belowdisplayskip}{\abovedisplayskip}

\section{Introduction} \label{sec:intro}
    Understanding how the geometry behind a black hole horizon is encoded in boundary correlation functions is an important question in holography. An eternal AdS black hole provides a natural setting to address this question. Although its two asymptotic boundaries are causally disconnected, the corresponding field theories are entangled in the thermofield double state~\cite{Maldacena:2001kr, Kraus:2002iv}. For heavy scalar operators inserted on opposite boundaries, the two-sided correlator admits a simple geometric interpretation in terms of spacelike geodesics that can turn behind the horizon. Varying the time separation $T$ between the insertions changes both the turning radius and the renormalized length $\ell$ of the geodesic. For a boundary operator of large conformal dimension, the dual bulk scalar field has a large mass $m$ in AdS units. In this limit, each isolated geodesic saddle selected by the thermal contour contributes a factor $e^{-m\ell}$~\cite{Louko:2000tp, Maxfield:2017rkn}.

    In planar AdS$_5$--Schwarzschild, several geodesics can connect the same boundary insertions. One of them approaches the singularity and becomes null as the boundary time approaches the bounce time $T_c$~\cite{Fidkowski:2003nf, Festuccia:2005pi}. Its geodesic contribution $e^{-m\ell}$ diverges in this limit. On the other hand, for a Hermitian scalar operator at coincident spatial points, the thermal correlator at inverse temperature $\beta$ satisfies
\begin{equation*}
    G_{LR}(T)=G_E(\beta/2+\ii T),\qquad
    |G_{LR}(T)|\leq G_E(\beta/2).
\end{equation*}
    This bound follows directly from the thermal spectral representation. In the thermal trace, energy transfers $\omega$ and $-\omega$ carry equal positive weights, and each pair contributes a term proportional to $\cos(\omega T)$. At $T=0$, corresponding to the Euclidean midpoint, all contributions add constructively. Since $|\cos(\omega T)|\leq 1$, the magnitude of the correlator cannot exceed its midpoint value. At later times, however, contributions from different frequencies can cancel, giving rise to real-time zeros.

    In AdS$_5$--Schwarzschild, the large-mass correlator on the  physical sheet is governed by two complex geodesics, while the singularity associated with the real bounce lies on a secondary sheet~\cite{Fidkowski:2003nf}. The corresponding steepest descent contour in the frequency plane passes through the two complex saddles and bypasses the real bounce~\cite{Festuccia:2005pi}. Studies of the thermal operator product expansion~\cite{Ceplak:2024bja, Ceplak:2025dds} and of spectral asymptotics~\cite{Jia:2025jbi, Valach:2026xjk} relate the locations of singularities in complex time to the travel times of bouncing null geodesics. In a complementary study, \cite{Chakravarty:2026les} examined the leading stringy corrections to bouncing singularities in thermal correlators and their effect on the asymptotic quasinormal spectrum. Thermal one-point functions of heavy scalar operators also encode proper times and distances behind the horizon~\cite{David:2022nfn}.

    In holographic flows to a Kasner singularity, the geodesic selected by Euclidean continuation becomes complex at an extremum of the boundary time~\cite{Frenkel:2020ysx}. Can the real-time zeros of the two-sided correlator locate such an extremum and measure its curvature? In the five-dimensional  Einstein--axion brane~\cite{Bardoux:2012aw,Andrade:2013gsa} we find that the first two zeros can occur before $T_c$, while the real bounce still connects the insertions. As the probe mass increases, the first zero approaches the time at which two other geodesics merge. The spacing between the zeros measures the curvature of the return-time map at this fold.

    In the Schwarzschild brane three branches meet at $T=0$. A radial cutoff shifts the merger of the midpoint branch with a second branch to positive $T$~\cite{Fidkowski:2003nf}.  The axion gradient keeps the merger at positive time even after we remove the cutoff. In units where the AdS and horizon radii are unity, let $T_a(E)$ be the boundary time separation for a radial geodesic of energy $E$ per unit mass. For axion strength $0<a<1$, this return time has a quadratic maximum $T_f$ at $E_f=-\sqrt a$. Two nearby real roots of $T_a(E)=T$ merge at $T_f$ and become a complex conjugate pair. At this fold the geodesics turn at $r_f=(1-a)^{1/4}$. On the third branch the turning radius tends to zero as $E\to+\infty$ and $T_a(E)\to T_c=\beta\sqrt{1-a}/2$. The fold and bounce times exchange order as $a$ increases.

    For $T_f<T<T_c$ the real bounce coexists with the complex pair. Which saddles contribute? A similar question arises for Fisher zeros in Kerr--AdS$_5$~\cite{Lee:2026gcb} and spinodals in Kerr--Newman--AdS$_4$~\cite{Lee:2026vje,Lee:2026zxf}. Here $T$ varies at fixed thermal state. The trace fixes the Fourier contour to the real energy axis. In the reduced geodesic integral, Picard--Lefschetz theory assigns zero weight to the bounce for $0<T<T_c$ and weight $+1$ to each complex saddle just beyond $T_f$. The conjugate contributions cancel when their phases differ by an odd multiple of $\pi$. Near the fold the classical phase difference grows as $m(T-T_f)^{3/2}$ and becomes of order one for $T-T_f=O(m^{-2/3})$. On this scale the saddles overlap. The cubic term in the action then gives an Airy profile. The first two zeros shift by the same amount at order $m^{-1}$, so this correction cancels in their spacing. At fixed $0<a<1$ we find
\begin{equation*}
    T_2^{\rm geo}-T_1^{\rm geo}
    =(\alpha_2-\alpha_1)
    \left(\frac{\sqrt a}{2(1-a)}\right)^{1/3}m^{-2/3}
    +O(m^{-4/3}),
\end{equation*}
    where $T_n^{\rm geo}$ is the $n$th positive zero of the reduced integral and $-\alpha_n$ the $n$th Airy zero in order of increasing magnitude. Since $\sqrt a/[2(1-a)]=-T_a''(E_f)/2$, the spacing measures the curvature of the return time at the fold.

    Solving the scalar wave equation outside the horizon locates the zeros independently of the geodesic times. At $a=1/2$ and operator dimension $\Delta=32$ we find $T_f<T_1^{\rm wave}<T_2^{\rm wave}<T_c$. A real geodesic thus joins the insertions at both zeros.  Continuing the spectral density to complex frequency also lets us derive the large-mass expansion directly from the wave equation. For fixed $0<a\le2/3$ we recover the leading Airy spacing and its first two relative corrections. The action fixes the $m^{-2/3}$ term and transverse fluctuations enter at order $m^{-1}$. At $a=1/2$ the corrected spacing agrees with the numerical result to within $0.13\%$ for $\Delta=16$, $32$, $48$, $64$.

    The variance of the same energy transfers fixes the curvature of $\log G_E$ at the Euclidean midpoint $u=\beta/2$. At large $\Delta$ this curvature determines $a$ and hence both $T_f/\beta$ and $T_c/\beta$ for this family of branes. We test this inference against the first zero and the fourth cumulant. At finite $\Delta$ the inferred squared bounce time can vanish while the bouncing geodesic still exists. As $a\to1$, $T_c/\beta$ vanishes while $T_f/\beta$ diverges. At $a=1$ the fold disappears. Using the exact scalar modes, we prove that for $\Delta>2$ the correlator at coincident spatial points remains positive at every finite real time and decreases with $|T|$.
    
\paragraph{Organisation of the paper.}
    In ~\ref{sec:geodesics} we locate the geodesic fold and identify the saddles selected by the thermal contour. In ~\ref{sec:foldwave} we show how their interference gives rise to real-time zeros and test the predicted spacing of the first two zeros against numerical solutions of the scalar wave equation. We then turn to the Euclidean correlator. In ~\ref{sec:wave} we infer the fold and bounce times from its midpoint curvature and assess the accuracy of this inference at finite $\Delta$. We end  with a discussion and future direction in ~\ref{sec:discussion}.The detailed calculations presented in Appendices~\ref{app:neutral}--\ref{app:matsubara}. Appendix~\ref{app:neutral} examines the geodesic cusp,Appendix~\ref{sec:endpoint} derives the fluctuation corrections and endpoint moments, and Appendix~\ref{app:matsubara} presents the spectral analysis and numerical calculations.

\section{Euclidean saddles and returning geodesics} \label{sec:geodesics}
    We start at $T=0$, where the insertions are half a thermal period apart, and follow the geodesic through the Euclidean midpoint as $T$ increases.

\subsection{Worldline action and thermal boundary conditions} \label{sec:action}
    With unit AdS and horizon radii, the static planar metric and worldline action for a probe of mass $m$ are
\begin{align}
    \dd s_L^2&=-f(r)\,\dd t^2+\frac{\dd r^2}{f(r)}+r^2\dd\mathbf{x}^2,
    \qquad\qquad f(1)=0, \label{eq:metric}
    \\
    S_L[X,e_L]&=\frac12\int_0^1\dd\lambda
    \left[\frac{g^L_{\mu\nu}\dot X^\mu\dot X^\nu}{e_L}-m^2e_L\right].
    \label{eq:lorentz}
\end{align}
    Here $X^\mu(\lambda)$ is the worldline parametrized by $\lambda$. Varying the einbein $e_L$ gives $g_L(\dot X,\dot X)=-m^2e_L^2$, where a dot denotes $\dd/\dd\lambda$. Continuing $t=-\ii\tau$ and $e_L=-\ii e$ sends $\ii S_L$ to $-I_E$, with
\begin{equation}
    I_E[X,e]=\frac12\int_0^1\dd\lambda
    \left[\frac{g^E_{\mu\nu}\dot X^\mu\dot X^\nu}{e}+m^2 e\right],
    \qquad \dd s_E^2=f\,\dd\tau^2+\frac{\dd r^2}{f}+r^2\dd\mathbf{x}^2 .
\end{equation}
    On the positive branch, eliminating $e$ gives $I_E=m\int\dd s_E$, extremized by Euclidean geodesics. Smoothness at a simple horizon fixes $\beta=4\pi/f'(1)$. For spatially coincident insertions at Euclidean separation $0<u<\beta$, the worldline approximation for a heavy Hermitian scalar operator $\mathcal O$ gives
\begin{equation}
    G_E(u)=\frac{1}{Z}\operatorname{Tr}
    \!\left[e^{-(\beta-u)H}\mathcal O e^{-uH}\mathcal O\right]
    \ \simeq\ \sum_\sigma A_\sigma(u)\,e^{-m\ell_\sigma(u)}.
    \label{eq:thermal}
\end{equation}
    Here $Z=\operatorname{Tr}e^{-\beta H}$, $\ell_\sigma$ is the renormalized length and $A_\sigma$ includes the fluctuation determinant and contour weight. The operator dimension satisfies $m^2=\Delta(\Delta-4)$ (Subsec.~\ref{sec:spacing}). For the Schwarzschild brane this sum reproduces the leading heavy-scalar terms in the thermal OPE~\cite{Rodriguez-Gomez:2021pfh} \footnote{For proper-time continuation of closed worldlines in the Kerr one-loop effective action (see~\cite{Dumlu:2017kfp}).}. The Euclidean geometry prepares the thermofield double state through evolution over half the thermal circle~\cite{Maldacena:2001kr, Botta-Cantcheff:2018brv}. To study its subsequent Lorentzian evolution, we analytically continue the separation of the insertions away from the Euclidean midpoint, keeping its real part fixed at $\beta/2$. Let $t_L$ and $t_R$ denote the future-directed boundary times. The two-sided correlator then depends on their sum $T=t_L+t_R$~\cite{Herzog:2002pc, Skenderis:2008dg},
\begin{equation}
    G_{LR}(T)=G_E\left(\frac{\beta}{2}+\ii T\right).
\end{equation}
    The conserved Euclidean momentum $q$ fixes the separation $u(q)$, so the real-time saddles satisfy $u(q)=\beta/2+\ii T$.

\subsection{The bounce and the finite-energy fold} \label{sec:axion}
    Linear axion sources let us vary the radial return time while keeping the geometry homogeneous and isotropic. The neutral five-dimensional model~\cite{Bardoux:2012aw, Andrade:2013gsa} has the Lorentzian action
\begin{equation}
    S_{\rm bulk}=\frac{1}{16\pi G_5}\int\dd^5x\,\sqrt{-g}
    \left[R+12-\frac12\sum_{I=1}^3
    g^{\mu\nu}\partial_\mu\psi_I\partial_\nu\psi_I\right].
    \label{eq:axaction}
\end{equation}
    Here $G_5$ is Newton's constant, $g=\det g_{\mu\nu}$, $R$ is the Ricci scalar and $\Lambda=-6$ in AdS units. The three canonically normalized massless axions $\psi_I$ source the geometry. The scalar $\varphi$ in \eqref{eq:probeaction} is a probe. By \eqref{eq:probedimension} each axion is dual to a dimension-four operator $\mathcal O_I$. The profiles $\psi_I=\alpha x^I$ solve $\nabla^2\psi_I=0$ in~\eqref{eq:metric} and induce the deformation
\begin{equation}
    \delta S_{\rm CFT}=\int\dd^4x\,\sum_{I=1}^3
    \psi_I^{(0)}(\mathbf x)\,\mathcal O_I(x),\qquad
    \psi_I^{(0)}(\mathbf x)=\alpha x^I .
\end{equation}
    The sources break spatial translations explicitly. Their common gradient $\alpha$ has units of inverse length. For $i=1,2,3$ the Ward identity reads~\cite{Andrade:2013gsa}
\begin{equation}
    \partial_t\langle T^t{}_i\rangle+\partial_j\langle T^j{}_i\rangle
    =\sum_{I=1}^3\langle\mathcal O_I\rangle\,\partial_i\psi_I^{(0)}
    =\alpha\langle\mathcal O_i\rangle .
\end{equation}
    For uniform perturbations the flux divergence vanishes. The response of $\mathcal O_i$ then allows the momentum density $T^t{}_i$ to relax. Energy is conserved because the sources are static. By shift symmetry $\psi_I\to\psi_I+c_I$, only gradients enter the axion stress tensor. Equal gradients along all three axes give
\begin{equation}
    R_{ij}+4g_{ij}
    =\frac12\sum_{I=1}^3\partial_i\psi_I\,\partial_j\psi_I
    =\frac{\alpha^2}{2}\delta_{ij}.
\end{equation}
    For~\eqref{eq:metric} we find $rf'(r)+2f(r)=4r^2-\alpha^2/2$. Imposing $f(1)=0$ gives
\begin{equation}
    a=\alpha^2/4,\qquad b=1-a,\qquad
    f_a(r)=r^2-a-\frac{b}{r^2}
    =\frac{(r^2-1)(r^2+b)}{r^2},\qquad
    \beta=\frac{2\pi}{2-a}.
    \label{axmetric}
\end{equation}
    Restoring the horizon radius, $a=\alpha^2/(4r_h^2)$ measures translation breaking. The momentum relaxation rate requires a separate linear response calculation. At $a=0$ momentum is conserved and the Schwarzschild brane has $f_0(r)=r^2-r^{-2}$ and $\beta=\pi$. At $a=1$, $|\alpha|=2r_h$ still breaks translations. This nonextremal brane has $f_1(r)=r^2-1$ and $\beta=2\pi$ in horizon units and admits exact scalar modes (\ref{app:endkernel}).

    We now vary $T$ at fixed $0<a<1$. Hyperbolic Schwarzschild--AdS$_5$ has the same radial geodesic equation~\cite{Bardoux:2012aw}. \footnote{For $F(R)=R^2/L^2-1-\mu/R^2$ with $F(R_h)=0$, $L^2F(R_h r)/R_h^2=f_a(r)$ at $a=L^2/R_h^2$. The spatial sections differ.} For branch splitting in spherical AdS$_5$  \cite{Fidkowski:2003nf}.

\subsubsection{Turning radius and limiting return time}
    Let $s$ be Euclidean arc length along the radial geodesic from the first insertion to the second. The conserved momentum per unit mass $q=f_a\,\dd\tau/\dd s$ fixes the radial motion through $(\dd r/\dd s)^2=f_a-q^2$. Integrating with the turn at $s=0$ gives
\begin{align}
    D_a(q)&=\sqrt{(q^2+a)^2+4b},&
    r^2(s)&=\tfrac12[q^2+a+D_a(q)\cosh(2s)], \nonumber\\
    \ell_a(q)&=\log[4/D_a(q)],&
    u_a'(q)&=-\frac{2(q^2+a)}{(q^2+a)^2+4b}.
    \label{eq:axgeod}
\end{align}
    We subtract $2\log R$ from the length at radial cutoff $R$. Endpoint variation gives $\dd\ell_a=q\,\dd u_a$, fixing $u_a'$ in~\eqref{eq:axgeod} by continuity at $q=0$. The orbit with $q=0$ crosses the Euclidean tip, so $u_a(0)=\beta/2$ and
\begin{equation}
    u_a(q)=\frac{\beta}{2}
    -\int_0^q \frac{2(p^2+a)\,\dd p}{(p^2+a)^2+4b}.
    \label{eq:euclideantimemap}
\end{equation}
    For real $q$ the map decreases and satisfies $u_a(-q)=\beta-u_a(q)$. Set $q=\ii E$ and $u_a(\ii E)=\beta/2+\ii T_a(E)$. A real Lorentzian orbit has $E=f_a\,\dd t/\dd s$ and $(\dd r/\dd s)^2=E^2+f_a$. Hence
\begin{equation}
    T_a(0)=0,\qquad
    T_a'(E)=\frac{2(E^2-a)}{(E^2-a)^2+4b},\qquad
    r_*^2=\tfrac12\!\left[a-E^2+\sqrt{(E^2-a)^2+4b}\right].
    \label{eq:axreal}
\end{equation}
    Here $r_*$ is the turning radius. For finite $E\ne0$ the orbit crosses the horizon, turns at $0<r_*<1$ and reaches the opposite boundary. On the bouncing branch $E>\sqrt a$, the orbit becomes null as $E\to+\infty$ and approaches the singularity with $r_*\sim\sqrt b/E$. Integrating $T_a'(E)=\sum_\pm[E^2+(\sqrt b\pm\ii)^2]^{-1}$ gives
\begin{equation}
    T_c(a)=\lim_{E\to+\infty}T_a(E)=\frac{\pi\sqrt b}{2-a}
    =\frac{\beta}{2}\sqrt{1-a},\qquad
    T_c-T_a(E)\sim\frac{2}{E}.
    \label{axTc}
\end{equation}
    The radial null travel time $T_c=2\,\mathrm{PV}\!\int_0^\infty \dd r/f_a(r)$ also gives the critical time of the Wheeler--DeWitt patch for the neutral axion brane and its hyperbolic counterpart~\cite{Carmi:2017jqz, Yekta:2020wup, Caceres:2022smh}. At $a=0$ the limiting bounce occurs at $T_c=\beta/2$. Near the midpoint, \eqref{eq:axreal} gives $T_0(E)=E^3/6+O(E^7)$, so three branches meet at $T=0$ (App.~\ref{app:neutral}). As $a\to1$, $T_c/\beta\to0$. At $a=1$ the radial equation $(\dd r/\dd s)^2=r^2+E^2-1$ allows returns only for $|E|<1$, with $r_*=\sqrt{1-E^2}$ and $T_{a=1}(E)=-2\operatorname{artanh}E$. The slope never vanishes, ruling out a finite-time fold. At $|E|=1$ the orbit reaches $r=0$ only at infinite proper length. For $|E|>1$ it ends there. The infinite-energy bounce disappears even though the Ricci scalar $-20+6a/r^2$ still diverges at the origin. A related endpoint occurs in the four-dimensional self-dual axion brane~\cite{Grozdanov:2026cut}.

\subsubsection{The fold of the midpoint branch}
    For $0<a<1$,~\eqref{eq:axreal} gives $T_a'(0)<0$. The branch through the Euclidean tip therefore has $E<0$ at small positive $T$. The return time reaches a quadratic maximum at $E_f=-\sqrt a$,
\begin{equation}
    T_a(E)=T_f-\frac{\sqrt a}{2b}(E-E_f)^2+O((E-E_f)^3),
    \qquad T_f=T_a(E_f).
    \label{eq:localtimefold}
\end{equation}
    Two negative-energy geodesics merge at $T_f$ and become a complex conjugate pair. This loss of real solutions at fixed background resembles a spinodal. For $E>\sqrt a$ the return time rises from $-T_f$ to $T_c$. Thus three real orbits coexist for $0<T<\min(T_f,T_c)$.

    The endpoint map also has extrema in charged AdS$_5$~\cite{Brecher:2004gn}. In flows to a Kasner interior~\cite {Frenkel:2020ysx}, the geodesic selected by Euclidean continuation likewise becomes complex at a boundary time extremum. In the backreacted two-dimensional model of~\cite{Batra:2026gbq} the merger occurs at complex time.

\begin{figure}[tbp]
    \centering\includegraphics[width=0.82\linewidth]{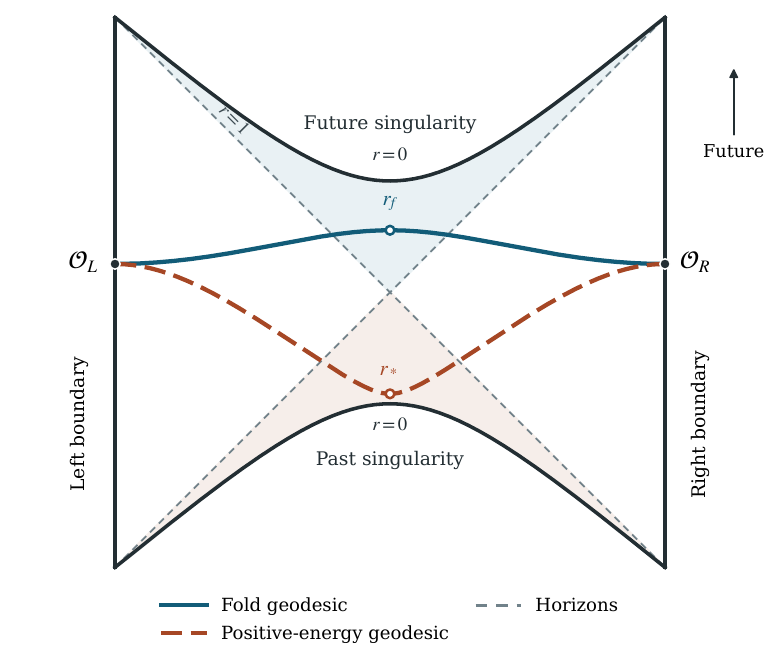}
    \caption{Two-sided brane at $a=1/2$ (planar directions suppressed). The spacelike geodesics share endpoints at $T_f$. Open circles mark the turns of the fold orbit (solid blue) at $r_f=2^{-1/4}\simeq0.841$ and the $E\simeq1.572$ orbit (dashed orange) at $r_*\simeq0.477$. On the latter branch the turn approaches $r=0$ as $E\to+\infty$.}
    \label{fig:penrose}
\end{figure}

\begin{figure}[tbp]
    \centering\includegraphics[width=0.92\linewidth]{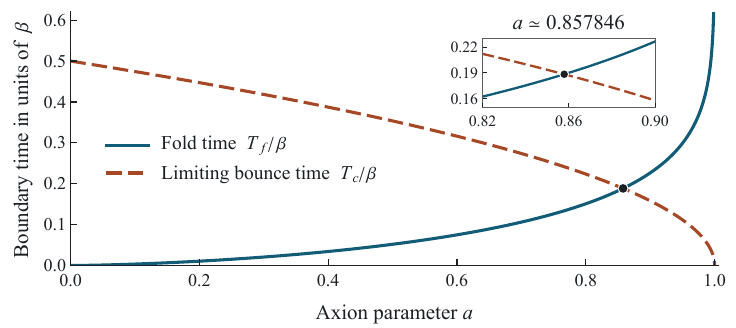}
    \caption{Fold and bounce times in thermal units. The interval $T_f<T<T_c$ in which the complex pair coexists with the real bounce closes at $a\simeq0.857846$.}
    \label{fig:foldtimes}
\end{figure}

    The merging orbits turn at finite radius $r_f$. Evaluating~\eqref{eq:axreal} at $E_f$ relates it to the limiting bounce time,
\begin{equation}
    r_f^4=1-a,\qquad r_f^2=\frac{2T_c}{\beta},\qquad r_f=r_*(E_f).
    \label{eq:foldradius}
\end{equation}
    Fig.~\ref{fig:penrose} shows both real orbits at $T=T_f$ for $a=1/2$, oriented from left to right with future-directed boundary times $t_L=t_R=T_f/2$. On the outward leg, $\dd t/\dd r=E/[f_a\sqrt{E^2+f_a}]$. With $\dd r_{\rm tort}/\dd r=1/f_a$, the $E<0$ orbit crosses the future horizon at finite $t+r_{\rm tort}$ and the $E>0$ orbit crosses the past horizon at finite $t-r_{\rm tort}$.
    Integrating to $E_f$ and setting $z=r_f^2$ gives
\begin{equation}
    \frac{2\pi T_f}{\beta}
    =\operatorname{arcosh}(1/z)-z\arccos z,\qquad
    \frac{T_c}{\beta}=\frac{z}{2}.
    \label{eq:foldtimes}
\end{equation}
    As $a\to0$, $T_f\sim a^{3/2}/3$ and $T_c/\beta\to1/2$. The times cross at $a\simeq0.857846$ (Fig.~\ref{fig:foldtimes}). At the crossing the fold orbit still turns at $r_f>0$, while $r_*\to0$ on the bouncing branch as $E\to+\infty$. As $a\to1$, $z\to0$ and $2\pi T_f/\beta=\log(2/z)+O(z)$, giving
\begin{equation}
    \frac{T_c}{\beta}\sim\exp(-2\pi T_f/\beta).
    \label{eq:timeasym}
\end{equation}
    At radial cutoff $R$ the separation is stationary at $E^2=a+2b/R^2$. There the Jacobi field $j$ vanishes at the second endpoint and remains nonzero at the turn. At $E^2=a$, $j(s_f)\to1$ as $R\to\infty$, but the normalized variation $j(s_f)/(P_iP_f)=T_R'(E)$ tends to zero. Here $P_i$ and $P_f$ are the endpoint radial velocities (App.~\ref{app:ray}).

\subsection{The energy contour of the thermal trace} \label{sec:pl}
    Several geodesics can join the same insertions. To determine which contribute, we insert energy eigenstates in~\eqref{eq:thermal} and set $\delta=u-\beta/2$. This gives
\begin{align}
    G_E(\beta/2+\delta)&=\int_\mathbb{R} e^{-m q\delta}\,\dd\mu_m(q),\nonumber\\
    \dd\mu_m(q)&=\frac{1}{Z}\sum_{i,j}
    e^{-\beta(\varepsilon_i+\varepsilon_j)/2}|\mathcal O_{ij}|^2
    \delta_{\rm D}\!\left(q-\frac{\varepsilon_j-\varepsilon_i}{m}\right)\dd q .
    \label{axmeasure}
\end{align}
   Here $|i\rangle$ and $|j\rangle$ are eigenstates of the boundary Hamiltonian $H$, with eigenvalues $\varepsilon_i$ and $\varepsilon_j$, respectively. The matrix element $\mathcal O_{ij}=\langle i|\mathcal O|j\rangle$ describes the transition from $|j\rangle$ to $|i\rangle$ induced by the scalar operator $\mathcal O$. Since $\mathcal O$ is Hermitian, $\mathcal O_{ji}=\mathcal O_{ij}^*$, so each pair of states contributes a non-negative spectral weight.The symbol $\delta_{\rm D}$ denotes the Dirac delta. Since the measure is positive and even, setting $\delta=\ii T$ and applying the triangle inequality gives
\begin{equation*}
    |G_{LR}(T)|
    =\left|\int_{\mathbb R}e^{-\ii mqT}\,\dd\mu_m(q)\right|
    \leq\int_{\mathbb R}\dd\mu_m(q)
    =G_E(\beta/2).
\end{equation*}
    The thermal trace thus fixes the integration contour to the real axis in $q=\omega/m$, where $\omega=\varepsilon_j-\varepsilon_i$. The scalar spectral density identifies $q$ with the geodesic momentum at large mass. Set $\nu=\Delta-2$, $\zeta=\omega/\nu$, $\mathbf p=\mathbf k/\nu$ and $p=|\mathbf p|$, where $\mathbf k$ is the spatial momentum and $k=|\mathbf k|$. For real $\zeta>0$ the exterior radial action $Z(\zeta,p)$ satisfies (App.~\ref{app:wavefold})
\begin{equation}
    2\partial_\zeta Z(\zeta,0)=-u_a(\zeta),\qquad
    2Z(\zeta,p)=2Z(\zeta,0)+\tfrac12 I(\zeta)p^2+O(p^4),\qquad
    I=\int_\gamma\frac{\dd s}{r^2}.
\end{equation}
    The thermal factor adds $\beta\zeta/2$ to $2Z$, and Gaussian integration over the three momenta gives $h\propto I^{-3/2}$. Since $\nu^2=m^2+4$, $\zeta=q[1+O(m^{-2})]$. The leading exponent per unit mass thus satisfies $W'(q)=\beta/2-u_a(q)$. With~\eqref{eq:euclideantimemap} and $W(0)=0$ we obtain
\begin{equation}
    W(q)=\sum_{\pm}\left[
    \frac{q}{d_\pm}\arctan\frac{q}{d_\pm}
    -\frac12\log\!\left(1+\frac{q^2}{d_\pm^2}\right)\right],
    \qquad d_\pm=1\pm\ii\sqrt b .
    \label{axrate}
\end{equation}
    The branches continue from $q=0$, with $W''=-u_a'>0$ on the real axis. The reduced integral with leading prefactor $h$ is
\begin{equation}
    G_{\rm geo}(T)=\int_{\mathbb R}\dd q\, h(q)\,e^{-m S(q,T)},\qquad
    S(q,T)=W(q)+\ii Tq .
    \label{eq:geointegral}
\end{equation}
    Stationarity gives $u_a(q)=\beta/2+\ii T$, precisely the geodesic boundary condition. We orient the real contour from left to right. In~\eqref{eq:geointegral}, descent of $e^{-mS}$ follows $\dd q/\dd\lambda=\overline{\partial_q S}$ with increasing $\Re S$ and constant $\Im S$. The dual flow decreases $\Re S$. Its oriented intersection number $n_\sigma$ with the contour gives the Picard--Lefschetz weight~\cite{Witten:2010cx, Tanizaki:2014xba}. For saddle selection by frequency contour deformation in a black hole perturbed by a shock wave  \cite{Horowitz:2023ury}.

\subsection{Continuation through the fold} \label{sec:finitecontour}
    We first determine the weight of the bounce, then follow the midpoint saddle through $T_f$ by translating the contour to $q=x-\ii v$. The poles of $W''$ at $\pm\sqrt b\pm\ii$ bound the strip $|\Im q|<1$. On each closed substrip $W'\to\pm\beta/2$ as $x\to\pm\infty$, so the vertical segments at infinity vanish for holomorphic prefactors of polynomial growth. We also recover $h\propto I^{-3/2}$ from the Van Vleck amplitude $[|u_a'|I^3]^{-1/2}$ by removing the Gaussian energy factor $(W'')^{-1/2}=|u_a'|^{-1/2}$ (appendices~\ref{app:ray} and~\ref{app:response}). To continue $I$, set $U=a+q^2$ and use
\begin{equation}
    e^{2\ii\sqrt b\,I}=\frac{U+2\ii\sqrt b}{U-2\ii\sqrt b}.
\end{equation}
    The ratio is holomorphic and omits zero and one in the strip. Thus the branch of $I$ positive at $q=0$ continues without zeros, with $I\sim 2/q^2$ at both ends.

\paragraph{The bouncing branch.}
    For $0<T<T_c$ let $E_b>\sqrt a$ solve $T_a(E_b)=T$. The imaginary axis avoids all four poles, allowing us to continue $W'(\ii E)=-\ii T_a(E)$ beyond the strip. Then
\begin{equation}
    S(\ii E_b,T)=\int_0^{E_b}\!\big[T_a(e)-T\big]\,\dd e<0,
    \qquad n_b=0 .
    \label{eq:realbranchweight}
\end{equation}
    By~\eqref{eq:axreal}, $T_a(e)<T$ for $0\le e<E_b$, while convexity gives $\Re S(x,T)=W(x)\ge0$ on the real contour. The dual flow from the bounce decreases $\Re S$ and therefore misses the contour. The gap persists in the lateral limit at every finite $E_b$. Endpoint variation gives $S=\ell_a(\ii E_b)-\ell_a(0)$ on shell, so \eqref{eq:axgeod}~and~\eqref{axTc} imply $S=2\log(T_c-T)+O(1)$ as $E_b\to+\infty$.

\paragraph{Before the fold.}
    Choose $0<v<\sqrt a$ and $T=T_a(-v)$ to pass through the midpoint saddle. Setting $A=x^2+a-v^2$ gives
\begin{equation}
    \partial_x^2\Re S(x-\ii v,T)=\Re W''(x-\ii v)
    =A\sum_{\pm}\frac{1}{A^2+(2vx\pm2\sqrt b)^2}.
    \label{eq:horizontalcurvature}
\end{equation}
    For $v<\sqrt a$, strict convexity gives a unique minimum at $x=0$ with weight one. This saddle approaches $q_f=-\ii\sqrt a$ as $v$ increases to $\sqrt a$. At fixed $0<T<T_f$ let $v_1<\sqrt a<v_2$ denote the two saddle depths. Between them $\partial_v S(-\ii v,T)=T-T_a(-v)<0$, so the action at $v_2$ lies below the minimum on the line through $v_1$. The dual flow from $v_2$ misses this line, giving zero weight.

\paragraph{After the fold.}
    For $\sqrt a<v<1$,~\eqref{eq:horizontalcurvature} changes sign once on $x>0$, at $x=\sqrt{v^2-a}$. Hence $\Re W'(x-\ii v)$ decreases from zero, then increases to $\beta/2$. Its unique positive zero $x_v$ fixes both saddles and the time,
\begin{equation}
    q_\pm=\pm x_v-\ii v,\qquad T(v)=-\Im W'(q_+),\qquad
    \frac{\dd T}{\dd v}=\frac{|W''(q_+)|^2}{\Re W''(q_+)}>0 .
    \label{eq:outgoingsaddles}
\end{equation}
    Differentiating $\Re W'(q_+)=0$ gives the last equality. As $v\downarrow\sqrt a$, $x_v\to0$ and $T(v)\to T_f$. Near the merger, inverting $W'(q_\pm)=-\ii T$ at $t=T-T_f>0$ gives
\begin{equation}
    q_\pm=-\ii\sqrt a\ \pm\sqrt{\frac{2b}{\sqrt a}}\,t^{1/2}
    -\ii\frac{b}{3a}\,t+O(t^{3/2}).
    \label{eq:foldsplit}
\end{equation}
    Reflection $q\mapsto-\bar q$ gives equal minima of $\Re S$ at $q_\pm$. Each dual flow strictly decreases $\Re S$ and thus meets the translated line only at its saddle. For Gaussian contours oriented from left to right, $\Re W''(q_\pm)>0$ fixes the signs of the weights in the reduced integral,
\begin{equation}
    n_+=+1,\qquad n_-=+1 .
    \label{eq:finiteweights}
\end{equation}
    For fixed $T>T_f$ reached by this deformation, we expand the action about each saddle $q_\sigma$ along the translated contour. Since $\partial_q S(q_\sigma,T)=0$, setting $q=q_\sigma+x$ gives
\begin{equation}
    S(q_\sigma+x,T)=S(q_\sigma,T)+\tfrac12 W''(q_\sigma)x^2+O(x^3).
\end{equation}
    Keeping the leading term $h(q_\sigma)$ in the prefactor and performing the Gaussian integral in~\eqref{eq:geointegral} gives
\begin{equation}
    G_{\rm geo}(T)\simeq
    \sum_{\sigma=\pm} n_\sigma h(q_\sigma)e^{-mS(q_\sigma,T)}
    \sqrt{\frac{2\pi}{mW''(q_\sigma)}} .
\end{equation}
    For real $T$, reflection $q_-=-\bar q_+$ implies $S(q_-,T)=\overline{S(q_+,T)}$, with the same conjugation property for $h$ and $W''$. Since both weights are unity by~\eqref{eq:finiteweights}, the two terms are complex conjugates and their sum reduces to
\begin{equation}
    2\,\Re\!\left[
    h(q_+)e^{-mS(q_+,T)}
    \sqrt{\frac{2\pi}{mW''(q_+)}}\right],
    \label{eq:finitegaussians}
\end{equation}
    where the square root has positive real part. At $T_f$, $W''(q_f)=0$ and the same left-to-right contour fixes the Airy integral.
\begin{figure}[tbp]
    \centering\includegraphics[width=\linewidth]{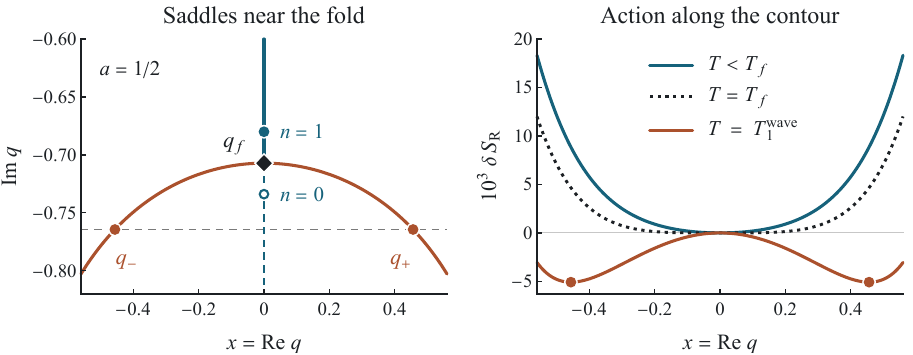}
    \caption{At $a=1/2$ the blue circles mark two saddles at the same  $T<T_f$. Only the midpoint saddle (filled circle) contributes.  The saddles merge at $q_f=-\ii/\sqrt2$ (diamond) and both contribute  thereafter. The right panel shows $\delta S_{\rm R}=\Re[S(x-\ii v,T)-S(-\ii v,T)]$  for $v=0.68$, $1/\sqrt2$ and $0.76435$. At the first wave zero  for $\Delta=32$, the dashed horizontal contour passes through $q_\pm$,  the two equal minima at $x=\pm0.45621$.}
    \label{fig:finitecontour}
\end{figure}
    For $a=1/2$, translating the contour in Fig.~\ref{fig:finitecontour} to $v=0.85$ gives $T/\beta=0.167095$. The deformation thus reaches beyond both wave zeros at $\Delta=32$ (Table~\ref{tab:spacing}).

\section{Real-time zeros of the thermal correlator} \label{sec:foldwave}
    We now locate the first cancellations between the conjugate saddles. Write $T_n^{\rm geo}$ and $T_n^{\rm wave}$ for the successive positive zeros of $G_{\rm geo}$ and $G_{LR}$, respectively, omitting the superscript when clear.

\subsection{The Airy profile and zero spacing}
    The Gaussian approximation \eqref{eq:finitegaussians} fails as $T\to T_f^+$. At fixed $0<a<1$, set $S_\pm=S(q_\pm,T)$ and $\delta T=T-T_f$. Since $\dd S_\pm/\dd T=\ii q_\pm$ by stationarity, the classical phase difference is
\begin{equation}
    m\,\Im(S_+-S_-)
    =\frac{4m}{3}\sqrt{\frac{2b}{\sqrt a}}\,(\delta T)^{3/2}
    +O\!\left(m(\delta T)^{5/2}\right),\qquad \delta T>0 .
\end{equation}
    At $\delta T=O(m^{-2/3})$ this phase difference is of order one and the Gaussian widths are comparable to the saddle separation. Set $y=q-q_f$ and $S_f=S(q_f,T_f)$. Since $W''(q_f)=0$, the action near the fold takes the form
\begin{equation}
    S=S_f+\sqrt a\,\delta T+\ii\delta T\,y
    -\frac{\ii\sqrt a}{6b}y^3+\frac{y^4}{24b}+O(y^5).
    \label{eq:foldcubic}
\end{equation}
    We balance the linear and cubic terms by setting
\begin{equation}
    \lambda_a=\left(\frac{\sqrt a}{2b}\right)^{1/3},\qquad
    w_m=\lambda_a m^{-2/3},\qquad s=\frac{\delta T}{w_m}.
\end{equation}
    By~\eqref{eq:localtimefold}, $\lambda_a^3=-T_a''(E_f)/2$, so the return time curvature fixes the width $w_m$ of the overlap region.

    Setting $\xi=\lambda_a m^{1/3}y$ on the oriented contour of Sec.~\ref{sec:finitecontour} gives $\int\dd\xi\,\exp[\ii(\xi^3/3-s\xi)]=2\pi\operatorname{Ai}(-s)$~\cite{ChesterFriedmanUrsell}. For large $m$ and bounded $s$,
\begin{equation}
    e^{m\sqrt a\,\delta T}
    \frac{G_{\rm geo}(T_f+\delta T)}{G_{\rm geo}(T_f)}
    =\frac{\operatorname{Ai}(-s)}{\operatorname{Ai}(0)}+O(m^{-1/3}).
    \label{eq:foldprofile}
\end{equation}
    Order the positive roots of $\operatorname{Ai}(-\alpha_n)=0$ by increasing magnitude. The first zero occurs at $T_f+\alpha_1w_m$ to leading order, with $\alpha_1=2.338107\ldots$.

    Let $\mathcal A(s)=\operatorname{Ai}(-s)$. The linear term in $h$ contributes a multiple of $\mathcal A'$ and the quartic term in $S$ a multiple of $\mathcal A^{(4)}=s^2\mathcal A-2\mathcal A'$. At each fixed Airy zero only the $\mathcal A'$ terms survive, giving the same shift $d_a/m$. For the first zero,
\begin{align}
    T_1^{\rm geo}&=T_f+\alpha_1 w_m+\frac{d_a}{m}
    +\frac{e_a}{m^{4/3}}+O(m^{-5/3}),\label{eq:foldzero}\\
    d_a&=-\ii\,\frac{h'(q_f)}{h(q_f)}-\frac{1}{6\sqrt a}
    =-\frac{3\sqrt a}{\pi\sqrt b}-\frac{1}{6\sqrt a},\qquad
    e_a=\alpha_1^2\lambda_a^2
    \left(\frac{\sqrt a}{5}+\frac{b}{18a^{3/2}}\right).
    \label{eq:nextfoldzero}
\end{align}
    The action fixes the $m^{-4/3}$ shift, proportional to $\alpha_n^2$ (App.~\ref{app:spacing}). Since $T_2-T_1$ cancels both $T_f$ and $d_a/m$, we normalize it by the leading Airy spacing,
\begin{equation}
    R_{12}=\frac{T_2-T_1}{w_m(\alpha_2-\alpha_1)},\qquad
    \alpha_2-\alpha_1=1.74984203\ldots .
    \label{eq:zerospace}
\end{equation}
    At fixed $0<a<1$ the first two corrections to $R_{12}^{\rm geo}$ follow from App.~\ref{app:spacing}. For fixed $0<a\le2/3$ the wave equation gives the same expansion,
\begin{equation}
    \boxed{R_{12}^{\rm wave}=1+c_{2/3}(a)\,m^{-2/3}
    +c_1(a)\,m^{-1}+O(m^{-4/3}) .}
    \label{eq:spacingseries}
\end{equation}
    As $m\to\infty$, the first zero of the boundary correlator tends to the peak return time $T_f$, while $m^{2/3}(T_2-T_1)$ measures its curvature $T_a''(E_f)$. The action fixes $c_{2/3}$, but $c_1$ also depends on the Jacobi prefactor. Using~\eqref{eq:spacingcoeffs}, $c_{2/3}=1.259428$ and $c_1=-1.520690$ at $a=1/2$.

\paragraph{Matching the two expansions.}
    At the fold the Fourier transform is exponentially small in $m$. To resolve its zeros we continue the density to complex frequency using the inverse Wronskian of two normalizable solutions joined around the horizon (App.~\ref{app:wavefold}). On the contour through $q_f$,~\eqref{eq:wavefoldcondition} reproduces the action and leading amplitude of \eqref{eq:geointegral}. The unknown relative $m^{-1}$ correction multiplies $\operatorname{Ai}(-s)$ and vanishes at its zeros. The bounds in (App.~\ref{app:wavecontour}) control the rest of the contour, exclude earlier zeros and require $a\le2/3$.

\subsection{Comparison with the scalar wave equation} \label{sec:spacing}
    For an independent test at finite mass, we solve the exterior wave equation for a minimally coupled probe $\varphi$ on $g_a$. Its action and equation of motion are
\begin{equation}
    S_\varphi=-\frac12\int\dd^5x\,\sqrt{-g_a}\,
    \left(g_a^{\mu\nu}\partial_\mu\varphi\,\partial_\nu\varphi+m^2\varphi^2\right),
    \qquad (\nabla_a^2-m^2)\varphi=0 .
    \label{eq:probeaction}
\end{equation}
   Here $g_a$ is the metric~\eqref{eq:metric} with $f=f_a$,
and $m$ is the mass of the probe scalar in AdS units.
We neglect its backreaction. In standard quantization,
the near-boundary behaviour $\Phi\propto r^{-\Delta}$ gives
\begin{equation}
    m^2=\Delta(\Delta-4),\qquad
    \Delta=2+\sqrt{4+m^2}.
    \label{eq:probedimension}
\end{equation}
    The source and response scale as $r^{\Delta-4}$ and $r^{-\Delta}$. We set $L=1$ and vary the probe dimension at fixed $a$, taking the probe limit before the large-mass limit.

    For an ingoing mode of unit horizon amplitude and boundary source $A(\omega,k)$, the flux gives $\rho(\omega,k)=2\omega/|A(\omega,k)|^2$ (App.~\ref{app:flux}). The thermal spectral representation is
\begin{equation}
    G_E(u,k)=\int_0^\infty\frac{\dd\omega}{2\pi}\,
    \rho(\omega,k)\,
    \frac{\cosh[(u-\beta/2)\omega]}{\sinh(\beta\omega/2)}.
    \label{eq:cftkms}
\end{equation}
    At coincident spatial points the momentum measure is $k^2\dd k/(2\pi^2)$. Continuing to $u=\beta/2+\ii T$ gives the normalized cosine transform
\begin{align}
    C_\Delta(x)&\equiv\frac{G_{LR}(\beta x)}{G_{LR}(0)}
    =\frac{\int_0^\infty\dd\omega\int_0^\infty\dd k\,
    B(\omega,k)\cos(x\beta\omega)}
    {\int_0^\infty\dd\omega\int_0^\infty\dd k\,B(\omega,k)},
    \qquad x=T/\beta,\nonumber\\
    B(\omega,k)&=\frac{k^2\omega}{|A(\omega,k)|^2\sinh(\beta\omega/2)}.
    \label{eq:axwave}
\end{align}
    Starting at $T=0$, we locate successive sign changes of $C_\Delta$
    independently of the geodesic times. App.~\ref{app:rootcheck}
    verifies the zero count for the finite spectral sums and tests
    the convergence of the spacing. At $\Delta=4$ the Euclidean
    dispersion relation provides an independent check of the flux
    normalization (App.~\ref{app:dispersion}).

\paragraph{Position of the first zero.}
    At $a=1/2$ and $\Delta=32$ the first two wave zeros lie between the fold and the limiting bounce time,
\begin{equation}
    \frac{T_f}{\beta}=0.051887
    < \frac{T_1}{\beta}=0.094406
    < \frac{T_2}{\beta}=0.136146
    < \frac{T_c}{\beta}=0.353553 .
\end{equation}
    The real bounce joins the insertions at both zeros. At the first wave zero the contributing saddles of the reduced integral are $q_\pm=\pm0.456207-0.764350\,\ii$. Truncating~\eqref{eq:foldzero} after the leading, $m^{-1}$ and $m^{-4/3}$ shifts gives $T_1^{\rm geo}/\beta=0.10347,0.09397,0.096425$, respectively. Direct integration of~\eqref{eq:geointegral} gives $0.09375431$, $0.69\%$ below the wave result.

\begin{figure}[tbp]
    \centering\includegraphics[width=\linewidth]{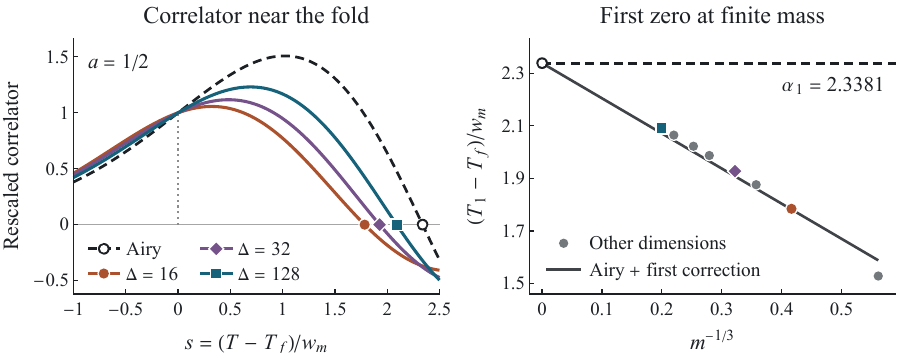}
    \caption{At $a=1/2$ the rescaled correlator  $e^{m\sqrt a(T-T_f)}G_{LR}(T)/G_{LR}(T_f)$ approaches  $\operatorname{Ai}(-s)/\operatorname{Ai}(0)$ (dashed, left) as $m$ increases. Matching symbols mark the first zero of each profile in both panels. On the right, the dashed line gives the Airy limit $\alpha_1$. The solid line gives the finite-mass prediction $\alpha_1+(d_a/\lambda_a)m^{-1/3}$ from~\eqref{eq:foldzero}.}
    \label{fig:foldwave}
\end{figure}

    At $a=1/2$ the scaled displacement $(T_1^{\rm wave}-T_f)/w_m$ approaches $\alpha_1$ slowly, rising from $1.784$ at $\Delta=16$ to $2.090$ at $\Delta=128$ (Fig.~\ref{fig:foldwave}). Extrapolating $T_1^{\rm wave}/\beta$ over $32\le\Delta\le128$ gives $0.05166$, slightly below $T_f/\beta=0.051887$. App.~\ref{app:rootcheck} tests sensitivity to the fit interval.

\paragraph{Spacing of the first two zeros.}
    The shift that slows this convergence cancels in $T_2-T_1$. At $a=1/2$ and $\Delta=32$, successive truncations of~\eqref{eq:spacingseries} give $1$, $1.13064$ and $1.07984$, compared with $R_{12}^{\rm wave}=1.08122$ (Table~\ref{tab:spacing}). Including both corrections keeps the error below $0.13\%$ at all four dimensions tested at $a=1/2$.

    At $\Delta=32$ and $a=0.35$ the truncated series overestimates the spacing by $1.17\%$. Using the full action with the leading prefactor reduces the error to $0.10\%$. At $a=0.65$ the two estimates fall short by $0.49\%$ and $0.39\%$, respectively. The errors decrease at $\Delta=48$ for both values of $a$. App.~\ref{app:rootcheck} examines later extrema at $\Delta=16$.
\begin{table}[tbp]
    \centering
    \small\setlength{\tabcolsep}{4pt}
    \begin{tabular}{rrccccccr}
        \toprule
        $a$ & $\Delta$ & $T_1/\beta$ & $T_2/\beta$ & $R_{12}^{\rm wave}$
        & $R^{(2/3)}$ & $R^{(1)}$ & $R_{12}^{\rm geo}$ & Error (\%) \\
        \midrule
        0.35 & 32 & 0.067974 & 0.107866 & 1.08806 & 1.15008 & 1.10077 & 1.08692 & $+1.169$ \\
        & 48 & 0.058681 & 0.088239 & 1.07296 & 1.11277 & 1.08065 & 1.07242 & $+0.717$ \\
        \addlinespace[2pt]
        $1/2$ & 16 & 0.117661 & 0.189133 & 1.10789 & 1.21831 & 1.10856 & 1.09959 & $+0.061$ \\
        & 32 & 0.094406 & 0.136146 & 1.08122 & 1.13064 & 1.07984 & 1.07906 & $-0.128$ \\
        & 48 & 0.084823 & 0.115753 & 1.06629 & 1.09816 & 1.06507 & 1.06536 & $-0.114$ \\
        & 64 & 0.079351 & 0.104469 & 1.05689 & 1.08043 & 1.05589 & 1.05638 & $-0.095$ \\
        \addlinespace[2pt]
        0.65 & 32 & 0.133807 & 0.178401 & 1.09088 & 1.13859 & 1.08553 & 1.08663 & $-0.490$ \\
        & 48 & 0.123825 & 0.156791 & 1.07324 & 1.10414 & 1.06958 & 1.07151 & $-0.341$ \\
        \bottomrule
    \end{tabular}
    \caption{First two wave zeros and their normalized spacing.
    $R^{(p)}$ denotes the expansion~\eqref{eq:spacingseries} through
    relative order $m^{-p}$, and $R_{12}^{\rm geo}$ follows from
    the full geodesic integral~\eqref{eq:geointegral}. The last column
    gives the percentage deviation $100(R^{(1)}/R_{12}^{\rm wave}-1)$
    before rounding. App.~\ref{app:rootcheck} examines the convergence
    of the spacing.}
    \label{tab:spacing}
\end{table}

\paragraph{Extracting the coefficient of $1/m$.}
    To test the Jacobi prefactor we set $\epsilon=m^{-1/3}$ and rewrite~\eqref{eq:spacingseries} as
\begin{equation}
    Y_a(\epsilon)\equiv\frac{R_{12}^{\rm wave}-1}{\epsilon^2}
    =c_{2/3}(a)+c_1(a)\epsilon+O(\epsilon^2).
\end{equation}
    The intercept measures the classical correction, while the slope at
    the origin probes the Jacobi prefactor. We extract both from the
    large-mass behaviour of the wave zeros (App.~\ref{app:wavecontour}).
    For all three axion strengths the fitted slopes agree with
    \eqref{eq:spacingcoeffs} within the fit variation (Table~\ref{tab:c1wave}). At $a=1/2$
    the fitted slope is $-1.5207$. Setting $h=1$ at fixed action gives
    $-0.3975$.
\begin{table}[htbp]
    \centering
    \small
    \begin{tabular}{cccccc}
        \toprule
        $a$ & $\widehat c_1$ & $\delta_{\rm fit}$ & $\delta_{\rm num}$
        & $c_1$ from \eqref{eq:spacingcoeffs} & $c_1$ for $h=1$ \\
        \midrule
        $0.35$ & $-1.4764$ & $1.9\times10^{-3}$ & $1.2\times10^{-6}$ & $-1.4759$ & $-0.1730$ \\
        $1/2$  & $-1.5207$ & $3.3\times10^{-4}$ & $3.4\times10^{-6}$ & $-1.5207$ & $-0.3975$ \\
        $0.65$ & $-1.5881$ & $2.5\times10^{-4}$ & $7.5\times10^{-6}$ & $-1.5881$ & $-0.4771$ \\
        \bottomrule
    \end{tabular}
    \caption{Coefficient of $1/m$ from the wave zeros. The variations
    $\delta_{\rm fit}$ and $\delta_{\rm num}$ measure the sensitivity
    of the slope to the fit and to the evaluation of the wave zeros,
    respectively (App.~\ref{app:wavecontour}). Setting $H_j=0$ for
    $j\ge1$ in App.~\ref{app:spacing} gives the last column,
    $-8/15+11b/(162a^2)$.}
    \label{tab:c1wave}
\end{table}

\subsection{Positivity at unit axion strength}
    As $a\to1$ the fold time diverges by~\eqref{eq:foldtimes}, so the fixed-$a$ expansion~\eqref{eq:spacingseries} cannot determine the sign at $a=1$. Here $\beta=2\pi$ and we can integrate~\eqref{eq:axwave} over momentum using the exact modes. For coincident spatial points and standard quantization with $\Delta>2$, App.~\ref{app:endkernel} gives
\begin{align}
    C_\Delta(T/\beta)&=\frac{\mathcal U_\Delta(T)}{\mathcal U_\Delta(0)},
    \nonumber\\
    \mathcal U_\Delta(T)&=\frac{1}{(1+\cosh T)^\Delta}
    +\int_0^\infty\frac{I_1(r)\sinh r}
    {r(\cosh T+\cosh r)^\Delta}\,\dd r .
    \label{eq:positiveendpoint}
\end{align}
    Here $I_1$ is the modified Bessel function of the first kind. Both terms are positive and decrease with $|T|$. The integrand at $T=0$ falls as $r^{-3/2}e^{-(\Delta-2)r}$ and bounds the integrand at every real time. Thus, without a large-mass approximation, $G_{LR}(T)$ stays positive at finite times and tends to zero as $T\to+\infty$.

\section{Geodesic times from the Euclidean midpoint} \label{sec:wave}
    Can we recover the fold time and curvature from the Euclidean correlator alone? At the thermal midpoint, the terms that cancel at a zero add with positive weights. The variance of the energy transfers gives the curvature of $\log G_E$. For the branes~ \eqref{axmetric}, this curvature fixes $a$ at large $\Delta$ and hence both geodesic times in thermal units.

\subsection{Midpoint curvature and the axion source}
    Normalize the weights in~\eqref{axmeasure} to unit sum and define the dimensionless energy transfer $Q=\beta(\varepsilon_j-\varepsilon_i)$. A displacement $\beta y$ along the thermal circle gives\footnote{Here and below, $\langle\cdot\rangle$ denotes the average over
energy transfers with respect to the normalized spectral
weights in~\eqref{axmeasure}.}
\begin{equation}
    M_\Delta(y)=\frac{G_E(\beta/2+\beta y,\mathbf0)}
    {G_E(\beta/2,\mathbf0)}
    =\langle\cosh(yQ)\rangle,\qquad |y|<\tfrac12 .
    \label{eq:cftgenerator}
\end{equation}
    The Kubo--Martin--Schwinger condition implies $M_\Delta(y)=M_\Delta(-y)$~\cite{Iliesiu:2018fao}. The vanishing odd derivatives constrain one-point functions in the thermal operator product expansion~\cite{Marchetto:2023xap, Buric:2025fye}. Even derivatives give moments of $Q$. Since $M_\Delta(\ii x)$ equals $C_\Delta(x)=\langle\cos(xQ)\rangle$ in~\eqref{eq:axwave}, the variance fixes both curvatures,
\begin{equation}
    \Delta K_\Delta\equiv
    \left.\partial_y^2\log M_\Delta\right|_0
    =-\left.\partial_x^2\log C_\Delta\right|_0
    =\langle Q^2\rangle .
    \label{eq:boundarygap}
\end{equation}
    With $\rho_{\rm loc}(\omega)=\int\dd^3k\,\rho(\omega,k)/(2\pi)^3$, differentiating the thermal kernel in~\eqref{eq:cftkms} gives
\begin{equation}
    K_\Delta=
    \frac{\displaystyle\int_0^\infty\!\dd\omega\,
    (\beta\omega)^2\,\rho_{\rm loc}(\omega)/\sinh(\beta\omega/2)}
    {\displaystyle\Delta\int_0^\infty\!\dd\omega\,
    \rho_{\rm loc}(\omega)/\sinh(\beta\omega/2)} .
    \label{eq:discmoment}
\end{equation}
    Operator normalization cancels. Shear and current sum rules require high-frequency subtractions~\cite{David:2011hy, David:2012cd}. Here the midpoint kernel suppresses this region exponentially. For fixed $0<a<1$ and large $\Delta$, the Euclidean geodesic gives $\log G_E=-\Delta\ell_a+O(1)$. Since $\partial_u\ell_a=q$, the midpoint curvature of the length is $1/p$ with $p\equiv u_a'(0)=-2a/(2-a)^2$. Thus~\eqref{eq:boundarygap} yields
\begin{equation}
    \boxed{\displaystyle K_\infty\equiv\lim_{\Delta\to\infty}K_\Delta
    =-\frac{\beta^2}{p}=\frac{2\pi^2}{a},\qquad
    r_f^4=\left(\frac{2T_c}{\beta}\right)^2
    =1-\frac{2\pi^2}{K_\infty}.}
    \label{axdiagnostic}
\end{equation}
    Thus $K_\infty$ fixes $T_c/\beta$ directly and $T_f/\beta$ through \eqref{eq:foldtimes}~and~\eqref{eq:foldradius}. Table~\ref{tab:axwave} compares the wave results with this limit. At $a=0$ the map starts at cubic order, so $p=0$. The quartic saddle gives a variance of order $\Delta^{3/2}$ under the assumptions of App.~\ref{sec:cuspmoments}.
\begin{table}[tbp]\centering
    \begin{tabular}{lrrrrr}
        \toprule
        $a$ & $K_4$ & $K_8$ & $K_{16}$ & $K_\infty$ & $(2T_c/\beta)^2$\\
        \midrule
        $0.50$ & 30.5075 & 33.8644 & 36.0353 & 39.4784 & 0.50\\
        $0.95$ & 19.0914 & 20.4013 & 20.6852 & 20.7781 & 0.05\\
        $1.00$ & 18.0867 & 19.3866 & 19.6570 & 19.7392 & $0$ (limit)\\
        \bottomrule
    \end{tabular}
    \caption{Wave results for $K_\Delta$ at three probe dimensions and geodesic predictions from~\eqref{axdiagnostic} (last two columns). The final zero denotes the $a\to1$ limit.}
    \label{tab:axwave}
\end{table}

\subsection{Predicting the first real-time zero} \label{sec:midzero}
\begin{figure}[tbp]
    \centering\includegraphics[width=.66\linewidth]{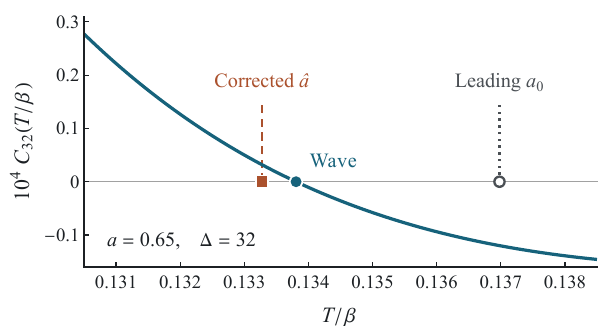}
    \caption{First zero at $a=0.65$ and $\Delta=32$. The filled circle marks the wave zero. The open circle and square give the predictions from $a_0$ and $\widehat a$, respectively, both through $d_a/m$ in~\eqref{eq:foldzero}.}
    \label{fig:midzero}
\end{figure}

    Two corrections enter $T_1/\beta$ at order $\Delta^{-1}$. Correcting the source inferred from $K_\Delta$ shifts $T_f$, while $d_a/m$ in \eqref{eq:foldzero} shifts the zero relative to the fold. Up to terms independent of $u$, $\log G_E=-\Delta\ell_a+\mathcal F+O(\Delta^{-1})$, where $\mathcal F(U,b)$ includes the conversion from $m$ to $\Delta$ and the Jacobi determinant (App.~\ref{app:response}). At fixed $b$, $U=a+q^2$ obeys $\partial_u U=0$ and $\partial_u^2 U=2/p^2$ at the midpoint. Hence
\begin{equation}
    K_\Delta=\frac{2\pi^2}{a}+\frac{K_1^{\rm fl}(a)}{\Delta}
    +O(\Delta^{-2}),\qquad
    K_1^{\rm fl}(a)=\frac{2\beta(a)^2}{[u'_a(0)]^2}
    \left.\frac{\partial\mathcal F}{\partial U}
    \right|_{U=a,\,b=1-a}.
    \label{eq:midzeroK}
\end{equation}
    Inverting gives
\begin{equation}
    a_0=\frac{2\pi^2}{K_\Delta},\qquad
    \widehat a=a_0+\frac{a_0^2 K_1^{\rm fl}(a_0)}{2\pi^2\Delta}
    =a+O(\Delta^{-2}).
    \label{eq:midzeroest}
\end{equation}
    At fixed $0<a<1$ the error in $\widehat a$ affects $T_1/\beta$ only beyond the orders in \eqref{eq:foldzero}. Evaluating the correction requires $a_0<1$, which can fail near $a=1$ (Subsec.~\ref{sec:limits}). For $a=0.65$ and $\Delta=32$, $K_{32}=29.83416$ gives $a_0=0.66163$ and $\widehat a=0.65041$. Through order $1/m$ this correction moves $T_1/\beta$ from $0.136979$ to $0.133275$, close to the wave zero $0.1338071$ (Fig.~\ref{fig:midzero}). Across $\Delta=16$, $32$, $48$ the absolute relative error drops from $1.67\%$--$4.37\%$ to below $0.40\%$. The source and truncation errors partly cancel. At $\Delta=32$ the exact source gives $0.133143$, or $0.000664$ below the wave zero. Using $\widehat a$ raises the prediction by $0.000132$. At fixed $\widehat a$ the $e_a/m^{4/3}$ term changes the error from $-0.40\%$ to $+1.66\%$. The two truncations bracket the wave zero at all three dimensions (Table~\ref{tab:midtruncation}).
\begin{table}[tbp]\centering
    \begin{tabular}{rrrrrr}
        \toprule
        $\Delta$ & $K_\Delta$ & $\widehat a$ & Through $m^{-1}$ &
        Through $m^{-4/3}$ & Wave\\
        \midrule
        16 & 29.34147 & 0.65208 & 0.157922 & 0.165635 & 0.158070\\
        32 & 29.83416 & 0.65041 & 0.133275 & 0.136031 & 0.133807\\
        48 & 30.00551 & 0.65016 & 0.123389 & 0.124945 & 0.123825\\
        \bottomrule
    \end{tabular}
    \caption{First zero $T_1/\beta$ at $a=0.65$ predicted from the midpoint curvature and $\Delta$ alone. The last column gives the first sign change of~\eqref{eq:axwave}.}
    \label{tab:midtruncation}
\end{table}

\subsection{Sign change of the fourth cumulant}
    The fourth cumulant tests the same inference using Euclidean data alone. At large $\Delta$ the midpoint curvature fixes the slope of $u_a(q)$ and, through $a$, its cubic term. Define $\kappa_j=\left.\partial_y^j\log M_\Delta(y)\right|_{y=0}$, so $\kappa_4=\langle Q^4\rangle-3\langle Q^2\rangle^2$, and set $R_\Delta=\Delta\kappa_4/\kappa_2^2$. Since $u_a''(0)=0$, differentiating $\partial_u\ell_a=q$ three times gives $\partial_u^4\ell_a|_{\beta/2}=-u_a'''(0)/p^4$. Thus
\begin{equation}
    \boxed{\displaystyle
    R_\infty\equiv\lim_{\Delta\to\infty}R_\Delta
     =\frac{u_a'''(0)}{p^2}
    =1-\frac{4(1-a)}{a^2}
    =1+\frac{2K_\infty}{\pi^2}-\frac{K_\infty^2}{\pi^4}.}
    \label{eq:boundaryshape}
\end{equation}
    Write the polynomial in~\eqref{eq:boundaryshape} as $F(K_\infty)$. For $a=0.95$ and $\Delta=32$ the wave equation gives $F(K_{32})=0.78389$ and $R_{32}=0.78536$. Inverting for $0<a<1$ yields $T_c/\beta=\sqrt{1-R_\infty}/[2(1+\sqrt{2-R_\infty})]$. Substituting $R_{32}$ gives $0.1102$, close to the geometric value $0.1118$. At $a_\kappa=2(\sqrt2-1)$ the cubic term vanishes and $R_\infty$ changes sign. Since $q=(u-\beta/2)/p+O((u-\beta/2)^5)$, the length has no quartic term. The leading fourth cumulant comes entirely from $\mathcal F_{UU}q^4/2$,
\begin{equation}
    R_\Delta(a_\kappa)=\frac{12\mathcal F_{UU}}{p^2\Delta}
    +O(\Delta^{-2})
    =\frac{1}{\Delta}\left(6-\frac{36}{\pi}+\frac{72}{\pi^2}\right)
    +O(\Delta^{-2}).
    \label{eq:kurtcorrection}
\end{equation}
    For $\mathcal F_{UU}$ we differentiate~\eqref{eq:jaccancel} at fixed $b$, then set $U=a_\kappa$, $b=a_\kappa^2/4$, so $p=-1/a_\kappa$ and $I=\pi/(2a_\kappa)$. Since $R_\infty'(a_\kappa)=4(2-a_\kappa)/a_\kappa^3>0$, the zero shifts to
\begin{equation}
    a_\kappa(\Delta)=a_\kappa-
    \frac{6-36/\pi+72/\pi^2}{R_\infty'(a_\kappa)\,\Delta}
    +O(\Delta^{-2})
    =a_\kappa-\frac{0.222740\ldots}{\Delta}+O(\Delta^{-2}).
    \label{eq:kurtshift}
\end{equation}
    At fixed $\Delta$ we locate $a_\kappa(\Delta)$ from the sign change
    of the fourth cumulant in the wave calculation. As predicted
    by~\eqref{eq:kurtshift}, the scaled shift tends to $0.222740\ldots$.
    The wave results approach this limit from above,
\begin{equation*}
    \setlength{\arraycolsep}{6pt}
    \begin{array}{lccccc}
        \toprule
        \Delta &8&16&32&64&128\\ \midrule
        a_\kappa(\Delta)&0.788579&0.811847&0.820846&0.824798&0.826650\\
        \Delta[a_\kappa-a_\kappa(\Delta)]&0.3188&0.2653&0.2426&0.2323&0.2274\\
        \bottomrule
    \end{array}
\end{equation*}
    The location of the sign change is stable under radial and
    spectral refinement.

\subsection{The bounce time at finite operator dimension} \label{sec:limits}
    Returning geodesics persist across the cumulant zero. Even the estimate of $(2T_c/\beta)^2$ can change sign as $K_\infty$ approaches $2\pi^2$ from above. At $a=0.95$ and $\Delta=4$, $K_4=19.0914<2\pi^2$ (Table~\ref{tab:axwave}) gives a negative estimate in \eqref{axdiagnostic} despite the geometric value $0.05$. We use the exact spectrum at $a=1$ to locate the sign change and cancel the leading order error.

\subsubsection{The midpoint curvature at \texorpdfstring{$a=1$}{a=1}} \label{sec:endprofile}
    At $a=1$ the scalar equation with $f=r^2-1$ is hypergeometric. Integrating the spectrum over frequency (App.~\ref{app:endkernel}) relates the curvature correction to the mean squared momentum,
\begin{equation}
    1-\frac{K_\Delta(1)}{2\pi^2}
    =\frac{3\Delta-2\langle k^2\rangle_n}{\Delta(2\Delta-1)},
    \qquad n=\Delta-1 .
    \label{eq:endpointmean}
\end{equation}
    Here $\langle\cdot\rangle_n$ denotes the normalized average over $k\ge0$ with weight $w_n(k)=k^2\Gamma(n+\ii\lambda)\Gamma(n-\ii\lambda)$, where $\lambda^2=k^2-1$. The weight on $k\ge0$ is $w_n(k)=k^2\Gamma(n+\ii\lambda)\Gamma(n-\ii\lambda)$ with $\lambda^2=k^2-1$. Compare $w_n$ with $w_n^{(0)}$, obtained by replacing $\lambda$ by $k$. The gamma product \cite{GradshteynRyzhik2014} gives
\begin{equation}
    \frac{w_n(k)}{w_n^{(0)}(k)}
    =\prod_{j=0}^{\infty}
    \left(1+\frac{1}{(n+j)^2+k^2-1}\right).
    \label{eq:weightratio}
\end{equation}
    For $n>1$ the product is regular even at $k<1$, where $\lambda$ is imaginary. The ratio decreases strictly with $k$, so its covariance with $k^2$ under $w_n^{(0)}\dd k$ is negative. Hence $\langle k^2\rangle_n<\langle k^2\rangle_n^{(0)}$. By the beta integral \cite{GradshteynRyzhik2014}, the Fourier transform of $\Gamma(n+\ii k)\Gamma(n-\ii k)$ on the real line is proportional to $H(t)=\cosh^{-2n}(t/2)$. Including the $k^2$ weight gives $\langle k^2\rangle_n^{(0)}=-H^{(4)}(0)/H''(0)=(3n+1)/2$. Inserting the bound on $\langle k^2\rangle_n$ in~\eqref{eq:endpointmean} gives
\begin{equation}
    \boxed{\displaystyle
    \frac{K_\Delta(1)}{2\pi^2}
    <1-\frac{2}{\Delta(2\Delta-1)}<1,\qquad \Delta>2 .}
    \label{eq:endbound}
\end{equation}
    At large $n$, momenta $k=O(\sqrt n)$ dominate. Expanding~\eqref{eq:exactend} and \eqref{eq:endkurt} in this region gives
\begin{align}
    \frac{K_\Delta(1)}{2\pi^2}
    &=1-\frac{1}{\Delta^2}-\frac{1}{\Delta^3}+O(\Delta^{-4}),
    \label{eq:endcurvature}\\
    R_\Delta(1)-F\big(K_\Delta(1)\big)
    &=\frac{8}{\Delta^4}+O(\Delta^{-5}).\label{eq:endresidual}
\end{align}
    The fourth cumulant satisfies the geodesic relation through order $\Delta^{-3}$, although $K_\Delta(1)$ falls below $2\pi^2$ at order $\Delta^{-2}$.

\subsubsection{Where the inferred squared time changes sign} \label{sec:resolution}
    To estimate $b=(2T_c/\beta)^2$, we replace $K_\infty$ by $K_\Delta$ in~\eqref{axdiagnostic} and obtain
\begin{equation}
    X_\Delta(a)=1-\frac{2\pi^2}{K_\Delta(a)} .
    \label{eq:rawestimate}
\end{equation}
    For fixed $0<a<1$, $X_\Delta(a)\to b>0$ as $\Delta\to\infty$, whereas~\eqref{eq:endbound} gives $X_\Delta(1)<0$. For large $\Delta$ continuity therefore guarantees a zero at $K_\Delta=2\pi^2$. Let $a_*(\Delta)$ be the zero nearest $a=1$. The geometric contribution $K_\infty/(2\pi^2)-1=b/(1-b)$ and the correction in~\eqref{eq:endcurvature} are comparable when $b=O(\Delta^{-2})$. Set $\xi=\Delta^2b$ and write
\begin{equation}
    H_\Delta(b)\equiv\frac{K_\Delta(1-b)}{2\pi^2}
    =\frac{1}{1-b}+\frac{C(b)}{\Delta}+\mathcal E_\Delta(b),
    \qquad C(b)=\frac{K_1^{\rm fl}(1-b)}{2\pi^2}.
    \label{eq:responseexpansion}
\end{equation}
    Equation~\eqref{eq:jaccancel} gives $C(b)=O(b^2)$. For some $b_0>0$ independent of $\Delta$, the radial equation bounds the derivative of the remainder (App.~\ref{app:response}),
\begin{equation}
    \sup_{0\le b\le b_0}
    |\partial_b\mathcal E_\Delta(b)|=O(\Delta^{-2}).
    \label{eq:responsebound}
\end{equation}
    Fix $L>1$. For sufficiently large $\Delta$ we can integrate this bound from the endpoint to any $b\le L/\Delta^2$, obtaining
\begin{equation}
    H_\Delta(b)-H_\Delta(0)
    =\frac{b}{1-b}+O(b\,\Delta^{-2}),\qquad 0\le b\le L/\Delta^2 ,
    \label{eq:responseincrement}
\end{equation}
    since $b^2/\Delta=O(b\,\Delta^{-3})$ here. Using~\eqref{eq:endcurvature} to expand $1-1/H_\Delta(b)$, we obtain
\begin{align}
    \Delta^2 X_\Delta(1-\xi/\Delta^2)
    &=\xi-1-\Delta^{-1}+O(\Delta^{-2}),\nonumber\\
    \xi_*\equiv\Delta^2[1-a_*(\Delta)]&=1+\Delta^{-1}+O(\Delta^{-2}).
    \label{eq:resolution}
\end{align}
    Equations~\eqref{eq:responseexpansion}~and~\eqref{eq:responsebound} give $H_\Delta'(b)=1+O(\Delta^{-2})$ throughout this interval. The zero is therefore unique there for large $\Delta$. At this zero the bounce time is
\begin{equation}
    \frac{T_c(a_*)}{\beta}
    =\frac{1}{2\Delta}+\frac{1}{4\Delta^2}+O(\Delta^{-3}).
    \label{eq:timeresolution}
\end{equation}
\begin{figure}[!htbp]
    \centering\includegraphics[width=.78\linewidth]{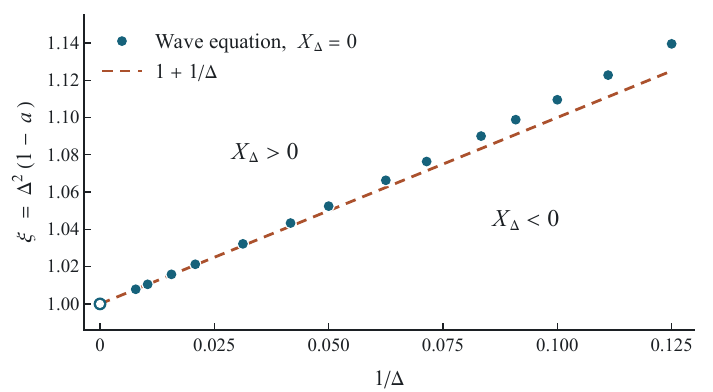}
    \caption{Sign of the inferred squared bounce time $X_\Delta$ near $a=1$. Filled circles mark $K_\Delta=2\pi^2$ at $\xi=\xi_*$. We solve the radial wave equation using the exact spectral density at $a=1$ as a reference. The dashed line gives $1+1/\Delta$ from~\eqref{eq:resolution} and the open circle its $\Delta\to\infty$ limit.}
    \label{fig:resolution}
\end{figure}
    For $\xi=1/2$, $1$, $2$, the wave results for $\Delta^2 X_\Delta$ approach $\xi-1$ from below as $\Delta$ increases from $8$ to $128$. At $\Delta=32$ we find $\xi_*=1.03222$, compared with $1.03125$ from~\eqref{eq:resolution} (Fig.~\ref{fig:resolution}). Here $X_{32}$ vanishes while $T_c/\beta=\sqrt{\xi_*}/64\simeq0.015875$.
    Replacing $2\pi^2$ in \eqref{eq:rawestimate} with the curvature at $a=1$ for the same operator cancels the endpoint correction. For $0\le b\le L/\Delta^2$,~\eqref{eq:responseincrement} gives
\begin{equation}
    \widetilde X_\Delta(a)\equiv 1-\frac{K_\Delta(1)}{K_\Delta(a)}
    =\frac{H_\Delta(b)-H_\Delta(0)}{H_\Delta(b)}
    =b\,[1+O(\Delta^{-2})] .
    \label{eq:cal}
\end{equation}
    The error now scales with $b$, so we must resolve the small difference $K_\Delta(a)-K_\Delta(1)$. At $\Delta=64$ and $\xi=1$ the wave calculation gives $\Delta^2X_\Delta=-0.015872$ before the endpoint correction and $\Delta^2\widetilde X_\Delta=1.000005$ afterwards, compared with $\Delta^2b=1$ (App.~\ref{app:response}).

\section{Discussion} \label{sec:discussion}
    The two-sided thermal correlator of a heavy scalar can change sign twice while a real bouncing geodesic still connects the insertions. We find this behaviour in the five-dimensional Einstein--axion black brane. At $a=1/2$ and $\Delta=32$, the exterior wave equation places both zeros between the fold time and the limiting bounce time,
\begin{equation*}
    T_f<T_1^{\rm wave}<T_2^{\rm wave}<T_c .
\end{equation*}
    To understand how these zeros arise, consider the geodesic connected to the Euclidean midpoint. At $T_f$ it merges with a second real geodesic behind the horizon. The two then continue as a complex conjugate pair. In the reduced geodesic integral, the thermal contour excludes the real bounce for $0<T<T_c$ and gives the two complex saddles equal weight just beyond $T_f$. Their interference produces the Airy profile that governs the first two zeros at large probe mass.

    The positions of these zeros reveal the shape of the return-time curve near its maximum. As $m$ increases, the first zero approaches $T_f$, while the spacing $T_2-T_1$ measures the curvature of $T_a(E)$ at $E_f$. Taking the difference cancels both $T_f$ and the common $1/m$ shift, leaving a leading term proportional to $[-T_a''(E_f)/2]^{1/3}m^{-2/3}$. This law holds in the reduced integral for fixed $0<a<1$. For fixed $0<a\leq 2/3$, we also derive it and its first two relative corrections from the scalar wave equation (\ref{app:wavecontour}). The geodesic action fixes the first correction, while transverse fluctuations enter the second (Table~\ref{tab:c1wave}).

    While the real-time zeros probe the fold, the Euclidean correlator also gives access to the bounce time. In this one-parameter family, the midpoint curvature $K_\infty=2\pi^2/a$ determines $a$ and hence both $T_f/\beta$ and $T_c/\beta$. The two times exchange order as $a$ increases. Even when they coincide, the merging geodesics turn at a finite radius, whereas the limiting bounce approaches the singularity. As $a\to1$, $T_f/\beta$ diverges and $T_c/\beta$ tends to zero. Resolving the small bounce time then becomes difficult at finite $\Delta$. The estimate of $(2T_c/\beta)^2$ obtained directly from the midpoint curvature passes through zero while $T_c/\beta$ is still approximately $1/(2\Delta)$ (Fig.~\ref{fig:resolution}). Using the midpoint curvature of the same operator at $a=1$ as a reference removes the leading $1/\Delta^2$ error in this estimate.

    At $a=1$ the fold disappears altogether. We find that for $\Delta>2$ the exact correlator at coincident spatial points remains positive at every finite real time and decreases with $|T|$. For sufficiently large fixed $\Delta$, the correlator remains positive on any given bounded time interval once $a$ is close enough to unity (\ref{app:response}). This result constrains how the first two zeros can disappear. If they persist as $a\to1$, they must move to arbitrarily late times. Alternatively, they may merge at some $a<1$. One can distinguish these possibilities by following the minimum between the zeros at fixed $\Delta$. At a merger, both $G_{LR}$ and $\partial_T G_{LR}$ vanish at the minimum.

    A complementary way to study the approach to $a=1$ is to take $\Delta\to\infty$ with $\xi=\Delta^2(1-a)$ fixed. For $\xi$ of order unity, the shift $|d_a|/m$ becomes comparable to the Airy width $w_m$, so the expansion at fixed $a$ is no longer uniform. The midpoint estimate of the squared bounce time changes sign in the same regime. A direct analysis of the scalar wave equation in this limit would show whether the Airy profile survives near the fold.

    A further question is how much information the zeros carry beyond the Euclidean midpoint curvature. In the Einstein--axion family, $K_\infty$ already fixes the leading spacing in thermal units for a given probe. Varying the Gauss--Bonnet coupling~\cite{Cheng:2014tya} and the axion gradient together would allow us to compare $(T_2-T_1)/\beta$ in distinct geometries with the same $K_\infty$.

    The mass dependence of the spacing could also help identify the origin of oscillations in rotating AdS black holes. With reflecting boundary conditions, a long-lived mode near the onset of superradiance~\cite{Dias:2011at} could dominate the correlator. In that case, consecutive zeros would lie roughly half an oscillation period apart. By varying the probe mass, one could test whether the spacing tracks the half-period inferred from the corresponding pole of the retarded correlator or follows the $m^{-2/3}$ law characteristic of a geodesic fold.

\section*{Acknowledgement}
    BHL is supported by the National Research Foundation of Korea (NRF) under grants RS-2020-NR049598, RS-2024-00339204, and RS-2026-25473640, and by the Overseas Visiting Fellow Program of Shanghai University. BHL thanks the Asia Pacific Center for Theoretical Physics (APCTP) and the Korea Institute for Advanced Study (KIAS) for their hospitality during visits in which part of this work was carried out. HL is supported by the Basic Science Research Program through the National Research Foundation of Korea (NRF), funded by the Ministry of Education (NRF-2022R1I1A2063176), and by the Dongguk University Research Fund of 2026. ST thanks the Center for Quantum Spacetime (CQUeST), Sogang University, for support for this work. We used OpenAI's ChatGPT (Astra 6.2) for coding assistance,particularly for Figs.~\ref{fig:foldwave} and~\ref{fig:resolution}, to cross-check analytical calculations, improve the presentation. The authors take full responsibility for the accuracy and content of the manuscript.

\appendix
\addtocontents{toc}{\protect\setcounter{tocdepth}{1}}
\section{Geodesic saddles at the cusp} \label{app:neutral}
    At $a=0$ the folds meet at the thermal midpoint. The quartic minimum of the action fixes the $T^{1/3}$ saddle splitting and the $m^{-1/4}$ width in $q$.

\subsection{Quartic action at the midpoint}
    With $f=r^2-r^{-2}$, $\beta=\pi$ and $D=\sqrt{q^4+4}$, the orbit~\eqref{eq:axgeod} reduces to
\begin{align}
    (\dd r/\dd s)^2&=f-q^2,\qquad r_*^2=(q^2+D)/2,\label{eq:turn}\\
    r^2(s)&=\tfrac12[q^2+D\cosh(2s)],\qquad
    \tau(s)-\tau(0)=\int_0^s\frac{q\,\dd v}{f(r(v))} .\label{eq:profile}
\end{align}
    At $r(\pm s_R)=R$ we have $2s_R=\operatorname{arcosh}[(2R^2-q^2)/D]$. Together with~\eqref{eq:euclideantimemap} this gives
\begin{align}
    \ell(q)&=\lim_{R\to\infty}[2s_R-2\log R]=\log(4/D),\label{length}\\
    \delta(q)&=u(q)-\beta/2=-\int_0^q\frac{2v^2}{v^4+4}\,\dd v .
    \label{eq:endpoint}
\end{align}
    At fixed separation $\beta/2+\delta$, the action per unit mass is $\Phi(q;\delta)=\ell(q)+q[\delta-\delta(q)]$. Since $\dd\ell=q\,\dd u$, $\partial_q\Phi=\delta-\delta(q)$ and $\Phi=\ell$ on shell. Near $q=0$,
\begin{align}
    \delta(q)&=-q^3/6+O(q^7),&
    \ell(q)&=\log 2-q^4/8+O(q^8),\\
    \Phi(q;\delta)&=\log 2+q\delta+q^4/24+O(q^8).
    \label{eq:quartic}
\end{align}
    The three saddles merge at $q=\delta=0$. For small $\delta<0$ the real root is $q\simeq(-6\delta)^{1/3}>0$.

\subsection{The conjugate pair and the real bounce} \label{app:complex}
    Set $\delta=\ii T$ and $q=\ii E$. Continuing from $D(0)=2$ and $r_*(0)=1$ gives
\begin{align}
    T(E)&=\int_0^E\frac{2z^2}{z^4+4}\,\dd z,\qquad T(E_\sigma)=T,
    \label{eq:map}\\
    \frac{I_{\rm ren}(E)}{m}&=\ell(\ii E)=\log\frac{4}{\sqrt{E^4+4}},&
    r_*^2(E)&=\frac{\sqrt{E^4+4}-E^2}{2}.
    \label{app:complexlength}
\end{align}
    As $T\to0^+$, set $w=(6T)^{1/3}$ and $\omega=e^{2\pi\ii/3}$. Inverting~\eqref{eq:map} gives
\begin{equation}
    E_k=w\omega^k+O(w^5),\qquad
    I_{{\rm ren},k}=m\left[\log 2-\frac{w^4\omega^k}{8}+O(w^8)\right],
    \qquad k=0,\pm1 .
    \label{eq:threesaddles}
\end{equation}
    All three turns approach the horizon, but the thermal contour selects the conjugate pair $k=\pm1$~\cite{Fidkowski:2003nf, Ceplak:2024bja}. Circling $T=0$ permutes the saddles while the finite-$\Delta$ trace remains analytic. For each saddle $\dd\ell/\dd T=-E$ implies, at leading exponential order,
\begin{equation}
    E_\sigma(T)\simeq \frac{1}{m}\,\partial_T\log G_\sigma(T).
\end{equation}
    The logarithmic derivative of the sum mixes both energies.
    Table~\ref{tab:saddles} lists the three solutions of~\eqref{eq:map}
    at $T=0.2$, together with their turning radii and actions.
\begin{table}[htbp]
    \centering
    \small
    \begin{tabular}{@{}lrrr@{}}
        \toprule
        Branch & $E$ & $r_*$ & $I_{\rm ren}/m$\\
        \midrule
        Real bounce & $1.114703$ & $0.745654$ & $0.529939$\\
        Upper complex & $-0.552241+0.878561\ii$ & $1.105809+0.275440\ii$ & $0.774496-0.134907\ii$\\
        Lower complex & $-0.552241-0.878561\ii$ & $1.105809-0.275440\ii$ & $0.774496+0.134907\ii$\\
        \bottomrule
    \end{tabular}
    \caption{Saddles at $T=0.2$ in units $r_h=L_{\rm AdS}=1$. Upper and lower refer to the sign of $\Im E$.}
    \label{tab:saddles}
\end{table}

\paragraph{The limiting bounce.} \label{sec:bounce}
    On the real branch $k=0$, $r_*\sim E^{-1}$ and $T_c-T(E)\sim2/E$ as $E\to+\infty$, with $T_c=\int_0^\infty 2z^2\,\dd z/(z^4+4)=\pi/2=\beta/2$. Since $\ell=2\log(T_c-T)+O(1)$, the bounce alone would give a divergent correlator. The thermal bound $|G_{LR}(T)|\le G_E(\beta/2)$ excludes this divergence on the real axis. The singularity lies on a secondary sheet~\cite{Fidkowski:2003nf}. In the eikonal limit, null travel times relate complex-time singularities to asymptotic quasinormal frequencies~\cite{Amado:2008hw}.

\subsection{Thermal contour near the cusp} \label{app:cuspcontour}
\begin{figure}[!htb]
    \centering\includegraphics[width=.89\linewidth]{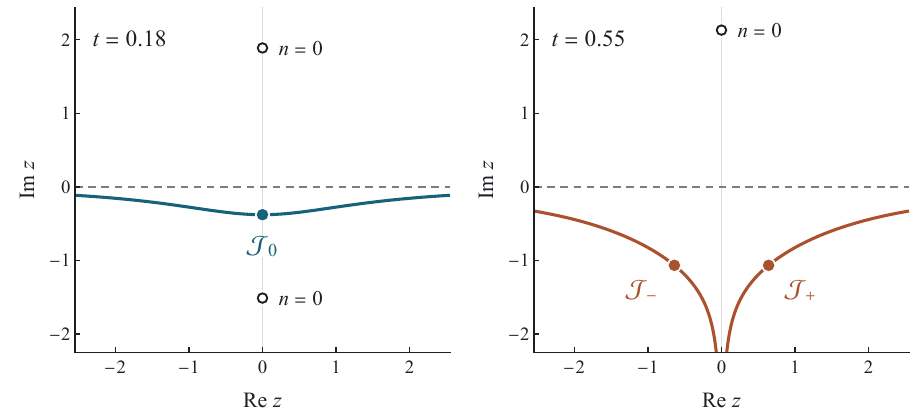}
    \caption{Thermal contour across the fold at $t=1/3$. Filled and open circles carry weights $+1$ and $0$. The real axis (dashed) and $\mathcal J_0$ run left to right. Above the fold $\mathcal J_-$ enters the lower imaginary sector from the left and $\mathcal J_+$ leaves it to the right.}
    \label{fig:axpl}
\end{figure}

    For $0<a\ll1$, set $q=\sqrt a\,z$ and $T=a^{3/2}t$ to balance the quadratic, quartic and time-dependent terms in the action. For bounded $z,t$,~\eqref{axrate} gives $S=a^2\phi+O(a^3)$, hence an $O(a)$ error in $mS$ at fixed $ma^2$. The reduced action and its saddle equation are
\begin{equation}
    \phi(z;t)=z^4/24+z^2/4+\ii tz,\qquad z^3+3z+6\ii t=0 .
\end{equation}
    For $0<t<1/3$ the real axis deforms to $\mathcal J_0$ through the shallower saddle on the negative imaginary axis. With $z=x+\ii y$, the thimble follows $y^3-(x^2+3)y-6t=0$ with $-1<y<0$ and approaches the real axis at both ends. At $t=1/3$ the lower saddles merge at $z=-\ii$, where $\partial_z^2\phi=(z^2+1)/2=0$. Above the fold both off-axis saddles contribute (Fig.~\ref{fig:axpl}). On Stokes lines we take the lateral limit of the oriented sum. The upper saddle $z=\ii y_+$ satisfies $y_+^3-3y_+=6t$, with $y_+>\sqrt3$ for $t>0$ and $y_+=2$ at the fold. Its dual flow decreases $\Re\phi$ from $\phi=y_+^2(2-y_+^2)/8<0$ and misses the real axis, where $\Re\phi\ge0$. This argument covers $E=O(\sqrt a)$. At finite $a$,~\eqref{eq:realbranchweight} excludes the bounce for $0<T<T_c$. For the undeformed Euclidean Fourier series (see~\cite{Arnaudo:2026der}).

\subsection{Energy fluctuations at the cusp} \label{sec:cuspmoments}
    As $a\to0$ the quadratic term vanishes and $K_\infty$ in~\eqref{axdiagnostic} diverges. At $a=0$ we have $W(q)=\Phi(q;0)-\log 2=q^4/24+O(q^8)$. Set $y=(m/24)^{1/4}q$ and assume that the normalized spectral prefactor tends uniformly to a nonzero constant for bounded $y$, with negligible tails in the second and fourth moments. The limiting weight $e^{-y^4}$ gives $\langle y^2\rangle=\Gamma(3/4)/\Gamma(1/4)$ and $\langle y^4\rangle=1/4$. Since $Q=\pi m q$ and $m/\Delta\to1$,
\begin{equation}
    \lim_{\Delta\to\infty}\frac{\kappa_2}{\Delta^{3/2}}
    =\pi^2\sqrt{24}\,\frac{\Gamma(3/4)}{\Gamma(1/4)}
    =16.3421\ldots .
    \label{eq:cuspvariance}
\end{equation}
    The normalized fourth cumulant $\kappa_4/\kappa_2^2$ approaches $\Gamma(1/4)^2/[4\Gamma(3/4)^2]-3=-0.81156\ldots$. As $\Delta$ increases from $32$ to $128$, $\kappa_2/\Delta^{3/2}$ decreases from $18.9645$ to $17.6765$, while $\kappa_4/\kappa_2^2$ increases from $-0.89066$ to $-0.85998$.

\section{Geodesic fluctuations and endpoint moments} \label{sec:endpoint}
    We derive the Jacobi prefactor and its contribution to the zero spacing at fixed $0<a<1$. Near $a=1$ we use the exact endpoint spectrum to compute the moments and bound their response to the axion source.

\subsection{The radial turn and the conjugate point} \label{app:ray}
\begin{figure}[!htb]
    \centering
    \includegraphics[width=\linewidth]{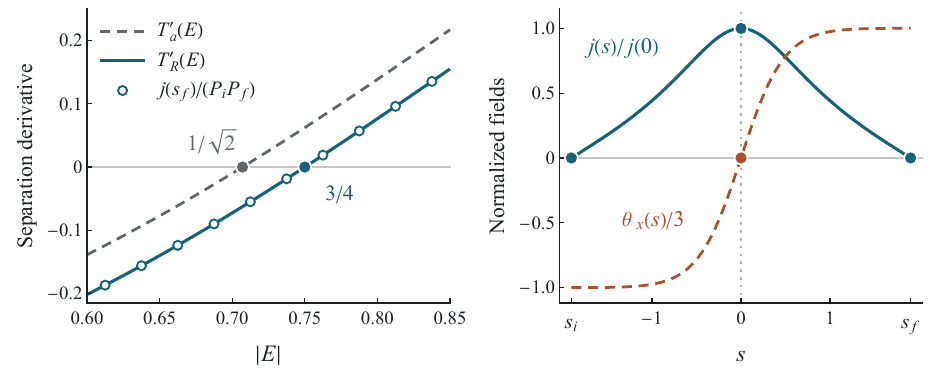}
    \caption{At $a=1/2$ the fold shifts from $|E|=1/\sqrt2$ at the boundary to $3/4$ at $R=4$ (left). Open circles give $j(s_f)/(P_iP_f)$. On the cutoff fold orbit (right), $\theta_x$ changes sign at $s_*=0$, where $j$ peaks. Focusing occurs at $s_f$.}
    \label{fig:axjac}
\end{figure}

    To distinguish the radial turn from a conjugate point, we compare two variations of the geodesic. Time and planar translations at fixed $E$ generate a twist-free congruence with tangent $U=(E/f_a,P,\mathbf0)$, $P=\dd r/\dd s$ and $P^2=E^2+f_a$. On each leg the timelike normal $N=(P/f_a,E,\mathbf0)$ and three planar unit vectors diagonalize the deformation tensor, with rates
\begin{equation}
    H_0=\frac{f_a'}{2P},\qquad H_x=\frac{P}{r}\quad
    \text{(three copies)},\qquad \theta=H_0+3H_x .
\end{equation}
    Since $R_{\mu\nu}U^\mu U^\nu=-(f_a''+3f_a'/r)/2=-4$, the spacelike Raychaudhuri equation~\cite{Visser:1992pz} becomes
\begin{equation}
    \frac{\dd\theta}{\dd s}
    =4-\frac{\theta^2}{4}-\frac34(H_0-H_x)^2 .
    \label{eq:axray}
\end{equation}
    On each leg $\theta=\dd\log(r^3|P|)/\dd s$. At the turn $r_*=r(s_*)$ the normal component of the time translation vanishes, as does $r^3|P|$. The planar volume density $r^3$ stays positive while $\theta_x=3P/r$ changes sign,
\begin{equation}
    \theta_x(s_*)=0,\qquad
    \left.\frac{\dd\theta_x}{\dd s}\right|_{s_*}
    =\frac{3 f_a'(r_*)}{2r_*}>0.
\end{equation}
    At the boundary fold $E^2=a$, $r_*^4=b$ fixes the slope at $6$ in AdS units for every $0<a<1$. The propagator requires a variation of the launch direction at the fixed initial point. Let $s_i,s_f$ denote the crossings of $r=R$ with $P_i<0<P_f$ and time separation $T_R(E)$. The normal Jacobi field $j=-g(N,\delta X)$ obeys
\begin{equation}
    j(s_i)=0,\quad j'(s_i)=1,\quad
    j''=\tfrac12 f_a''(r)j,\qquad
    j(s_f)=P_iP_f\,T_R'(E).
    \label{eq:axjac}
\end{equation}
    At launch $\partial_E U=N/P_i$, so $\delta E=P_i$ sets $j'(s_i)=1$. Projecting $\delta X=T_R'(E)\,\delta E\,\partial_t$ at arrival onto $N$ removes any tangential shift and gives~\eqref{eq:axjac}. The translation field $P$ obeys the same equation. Its Wronskian $Pj'-P'j=P_i$ gives $j(s_*)=-2P_i/f_a'(r_*)>0$ at the turn. Each planar factor at $s_f$ is $R^2\int_{s_i}^{s_f}\dd s/r^2>0$. Hence the Jacobi determinant vanishes and the Gaussian Van~Vleck amplitude diverges precisely when $T_R'(E)=0$. Set $V=E^2-a$, $D_L^2=V^2+4b$ and $P_R=\sqrt{f_a(R)+E^2}$. At equal cutoffs the length is $\operatorname{arcosh}[(2R^2+V)/D_L]$. Differentiating and using $\dd\ell=-E\,\dd T_R$ gives
\begin{equation}
    T'_R(E)=\frac{2(R^2 V-2b)}{R P_R D_L^2},\qquad
    E_{\rm fold,R}^2=a+\frac{2b}{R^2}.
\end{equation}
    At fixed $E$, $j(s_f)/(P_iP_f)\to T_a'(E)$ as $R\to\infty$. For $E^2=a$, $T'_R=-1/(R P_R)$ gives $j(s_f)=P_R/R\to1$. At the cutoff fold $R^2 V=2b$,~\eqref{eq:axjac} has the exact solution
\begin{equation}
 j(s)=\frac{R^2-r^2(s)}{2P_R\,r(s)},\qquad
 j'(s_i)=1,\qquad j'(s_f)=-1.
\end{equation}
    Applying $\partial_s^2-f_a''(r)/2$ gives $(R^2V-2b)/(P_Rr^3)=0$. Between its two simple zeros $j$ stays positive. For $a=1/2$ and $R=4$, direct integration gives $j(s_*)=2.326451$ and $|j(s_f)|<5\times10^{-12}$ (Fig.~\ref{fig:axjac}).

\subsection{Fluctuation corrections to the Airy spacing} \label{app:spacing}
    Since $d_a/m$ cancels in $T_2-T_1$, the first two relative corrections require $T_n^{\rm geo}$ through $m^{-5/3}$. Set $\mathcal A(s)=\operatorname{Ai}(-s)$, $\epsilon=m^{-1/3}$ and $H_j=\ii^j h^{(j)}(q_f)/(j!\lambda_a^j h(q_f))$. The next terms in~\eqref{eq:foldcubic} are $-\ii a^{3/2}y^5/(20b^2)$ and $a y^6/(20b^2)$. Define
\begin{equation}
    k_4=\frac{1}{24b\lambda_a^4},\qquad
    k_5=\frac{a^{3/2}}{20b^2\lambda_a^5},\qquad
    k_6=\frac{a}{20b^2\lambda_a^6}.
\end{equation}
    Using $\xi\mapsto\ii\partial_s$ in the Fourier integral gives $\mathcal A+\epsilon F_1+\epsilon^2 F_2+\epsilon^3 F_3+O(\epsilon^4)$ up to a nonzero factor, with
\begin{align}
    F_1&=H_1 \mathcal A'-k_4 \mathcal A^{(4)},\nonumber\\
    F_2&=H_2 \mathcal A''-(k_5+H_1 k_4)\mathcal A^{(5)}
    +\tfrac12 k_4^2 \mathcal A^{(8)},\label{eq:nextairy}\\
    F_3&=H_3 \mathcal A^{(3)}+(k_6-H_1 k_5-H_2 k_4)\mathcal A^{(6)}
    +(k_4 k_5+\tfrac12 H_1 k_4^2)\mathcal A^{(9)}
    -\tfrac16 k_4^3 \mathcal A^{(12)}.\nonumber
\end{align}
    A smooth relative $O(1/m)$ correction to $h$ changes $F_3$ by a multiple of $\mathcal A$, which vanishes at $\alpha_n$. At each root the recurrence $\mathcal A^{(j+2)}=-s\mathcal A^{(j)}-j\mathcal A^{(j-1)}$ for $j\ge1$ gives $(\mathcal A'',\mathcal A^{(4)},\mathcal A^{(5)},\mathcal A^{(8)})/\mathcal A'=(0,-2,\alpha_n^2,-12\alpha_n^2)$. Writing $s_{(n)}=\alpha_n+s_1\epsilon+s_2\epsilon^2+s_3\epsilon^3+\cdots$, we obtain
\begin{equation}
    s_1=-(H_1+2k_4),\qquad s_2=\alpha_n^2(k_5+4k_4^2).
\end{equation}
    At $\alpha_n$ the $H_1k_4$ terms cancel in $F_2+s_1F_1'$ and $\mathcal A''=0$ removes $H_2$. Thus the action alone fixes $s_2$. For $n=1$, $T_1^{\rm geo}=T_f+\lambda_a m^{-2/3}s_{(1)}$ gives $d_a=\lambda_a s_1$ and $e_a=\lambda_a s_2$. Substituting $I(0,b)=\pi/(2\sqrt b)$ and $I_U(0,b)=-1/(2b)$ recovers~\eqref{eq:nextfoldzero}. At order $\epsilon^3$, with all derivatives evaluated at $\alpha_n$,
\begin{equation}
    s_3 \mathcal A'=-\tfrac16 s_1^3 \mathcal A^{(3)}
    -s_2 F_1'-\tfrac12 s_1^2F_1''-s_1F_2'-F_3 .
\end{equation}
    The recurrence gives $s_3=\alpha_n c_1$, where
\begin{equation}
    c_1=\tfrac13 H_1^3-2H_1^2 k_4-H_1H_2+4 H_2 k_4
    +\tfrac{176}{3}k_4^3+40 k_4 k_5+H_3-6 k_6 .
\end{equation}
    The relative correction $c_1/m$ is the same for every fixed pair. For the first pair $c_{2/3}=(\alpha_1+\alpha_2)(k_5+4k_4^2)$. Substituting $h\propto I^{-3/2}$ gives
\begin{align}
    c_{2/3}(a)&=(\alpha_1+\alpha_2)\lambda_a
    \left(\frac{\sqrt a}{5}+\frac{b}{18a^{3/2}}\right),\nonumber\\
    c_1(a)&=-\frac{8}{15}+\frac{11b}{162a^2}
    -\frac{\sqrt b}{\pi a}-\frac{2a}{\pi\sqrt b}
    -\frac{4}{\pi^2}+\frac{8a}{\pi^3\sqrt b},\qquad b=1-a .
    \label{eq:spacingcoeffs}
\end{align}
    Both coefficients diverge as $a\to0$ or $a\to1$.

\subsection{The exact correlator at \texorpdfstring{$a=1$}{a=1}} \label{app:endkernel}
    For $f=r^2-1$ the scalar equation is solvable on a general transverse base~\cite{Oliva:2010xn}. At the fixed eigenvalue it reduces to the Rindler--AdS equation~\cite{Ahn:2020bks}. We use the flat measure $k^2\dd k/(2\pi^2)$. Up to a phase, the unit ingoing mode has boundary source
\begin{equation}
    A=\frac{\Gamma(1-\ii\omega)\Gamma(\Delta-2)}
    {\Gamma(B_+)\Gamma(B_-)},\qquad
    B_\pm=\frac{\Delta-1-\ii\omega\pm\ii\sqrt{k^2-1}}{2}.
    \label{eq:endpointsource}
\end{equation}
    For the four-dimensional self-dual axion brane, exact results include transport~\cite{Davison:2014lua} and the local two-sided correlator~\cite{Grozdanov:2026cut}.

    Set $\beta=2\pi$, $n=\Delta-1>1$ and $\lambda=\sqrt{k^2-1}$, taking $\lambda=\ii\sqrt{1-k^2}$ for $k<1$. At coincident spatial points~\eqref{eq:axwave} gives
\begin{align}
    C_\Delta(T/\beta)
    &=\frac{\int_0^\infty\dd k\,w_n(k)H_k(T)}
    {\int_0^\infty\dd k\,w_n(k)},\qquad
    w_n(k)=k^2\Gamma(n+\ii\lambda)\Gamma(n-\ii\lambda),\nonumber\\
    H_k(T)&={}_2F_1\!\left(n+\ii\lambda,n-\ii\lambda;
    n+\tfrac12;-\sinh^2(T/2)\right).
    \label{eq:endprofile}
\end{align}
    The identity $|\Gamma(1-\ii\omega)|^2=\pi\omega/\sinh(\pi\omega)$ cancels the thermal kernel. Set $P=(n+\ii\lambda)/2$, $S=(n-\ii\lambda)/2$ and $v=\omega/2$. Both $P$ and $S$ have positive real parts even for $k<1$. Applying Barnes' first lemma \cite{GradshteynRyzhik2014} to the even product $\Gamma(P\pm\ii v)\Gamma(S\pm\ii v)$ on $\mathbb R$ gives $w_n(k)$ including the measure. Shifting $P\to P+1$ inserts $P^2+v^2$. Dividing by the original integral and subtracting $P^2$ gives $\langle v^2\rangle_k=PS/(2n+1)$, so
\begin{equation}
    \langle\omega^2\rangle_k=\frac{n^2+\lambda^2}{2n+1}.
    \label{eq:condmoment}
\end{equation}
    Averaging with weight $w_n(k)\dd k$ on $[0,\infty)$ gives
\begin{equation}
    K_\Delta(1)=\frac{4\pi^2}{\Delta(2\Delta-1)}
    \left[\Delta(\Delta-2)+\langle k^2\rangle_n\right].
    \label{eq:exactend}
\end{equation}

    To recover the time dependence, pair the gamma factors using
\begin{equation}
    \frac{\Gamma(P+\ii v)\Gamma(S-\ii v)}{\Gamma(n)}
    =\int_{-\infty}^{\infty}
    \frac{e^{(P+\ii v)t}}{(1+e^t)^n}\,\dd t .
\end{equation}
    Exchange $P,S$ for the second pair. The Fourier phase $e^{-\ii\omega T}$ fixes $t_1+t_2=2T$. Setting $z=e^{t_1}/(1+e^{t_1})$ gives \mbox{$e^{-(n+\ii\lambda)T}{}_2F_1(n,n+\ii\lambda;2n;1-e^{-2T})$} after normalization at $T=0$. A quadratic transformation yields $H_k(T)$ in~\eqref{eq:endprofile}. Its Taylor series reproduces~\eqref{eq:condmoment} and gives
\begin{equation}
    \langle\omega^4\rangle_k=\frac{U_k(3U_k+4n)}{(2n+1)(2n+3)},
    \qquad U_k=n^2+k^2-1 .
\end{equation}
    The variance depends on $k$, so we average the raw moments before forming the cumulant. With $\bar U=\langle U_k\rangle_n$,
\begin{equation}
    R_\Delta(1)=\frac{\Delta}{2n+3}\left[
    \frac{3(2n+1)\operatorname{Var}_n(k^2)}{\bar U^2}
    +\frac{4n(2n+1)}{\bar U}-6\right].
    \label{eq:endkurt}
\end{equation}

\paragraph{Positivity after momentum integration.}
    With $t_{1,2}=T\pm x$ and
\begin{equation}
    f_T(x)=(\cosh T+\cosh x)^{-n},\qquad
    \widehat f_T(\lambda)=\int_{\mathbb R}
    e^{\ii\lambda x}f_T(x)\,\dd x ,
\end{equation}
    the beta integrals give $H_k(T)=\widehat f_T(\lambda)/\widehat f_0(\lambda)$, where
\begin{equation}
    \widehat f_0(\lambda)=
    \frac{2^n\Gamma(n+\ii\lambda)\Gamma(n-\ii\lambda)}{\Gamma(2n)} .
\end{equation}
    Thus $w_n(k)H_k(T)\propto k^2\widehat f_T(\sqrt{k^2-1})$. To recover a Fourier transform in $k$, use
\begin{equation}
    \frac{\sin(t\sqrt{k^2-1})}{\sqrt{k^2-1}}
    =\int_0^t\cos(kx)\,I_0\!\left(\sqrt{t^2-x^2}\right)\dd x ,
    \qquad t>0.
\end{equation}
    Both sides equal $t$ times the spherical average of $\exp[t(\mathbf e_1+\ii k\mathbf e_3)\cdot\mathbf n]$ over $\mathbf n\in S^2$. Rotational invariance and analytic continuation give the left side, including $k<1$ and, by continuity, $k=1$. Azimuthal integration with $x=t\cos\theta$ gives the right side.

    Differentiate in $t$ and integrate against $2f_T(t)$ on $t>0$. The upper limit contributes $\widehat f_T(k)$. Using $I_0'=I_1$, exchanging integrals and setting $r=\sqrt{t^2-x^2}$ gives
\begin{equation}
    \widehat f_T(\sqrt{k^2-1})=\widehat g_T(k),\qquad
    g_T(x)=f_T(x)+\int_0^\infty
    I_1(r) f_T\!\left(\sqrt{x^2+r^2}\right)\dd r .
\end{equation}
    For $n>1$, $n\sqrt{x^2+r^2}-r\ge(n-1)\sqrt{x^2+r^2}$ ensures absolute convergence and exponential decay of $g_T$ and its derivatives. Since $f_T$ is even and analytic, the origin is regular. Fourier inversion gives
\begin{align*}
    \int_0^\infty k^2\widehat g_T(k)\,\dd k
    &=-\pi g_T''(0)
    =-\pi\left[f_T''(0)+\int_0^\infty I_1(r)
    \frac{f_T'(r)}{r}\,\dd r\right]\\
    &=\pi n\,\mathcal U_\Delta(T).
\end{align*}
    Normalizing at $T=0$ proves \eqref{eq:positiveendpoint} for $\Delta>2$. For all eight correlator values in Table~\ref{tab:endprofile}, \eqref{eq:endprofile} and \eqref{eq:positiveendpoint} agree within $2\times10^{-15}$. The wave calculation reproduces every entry to the absolute accuracy $5\times10^{-7}$.
\begin{table}[!htb]\centering
    \begin{tabular}{rrrrr}
        \toprule
        $\Delta$ & $K_\Delta(1)$ & $R_\Delta(1)$ & $C_\Delta(0.05)$ & $C_\Delta(0.10)$\\
        \midrule
        4  & 18.086743 & 1.367611 & 0.913958 & 0.701564\\
        8  & 19.386593 & 1.072801 & 0.824456 & 0.466568\\
        16 & 19.656959 & 1.016738 & 0.676033 & 0.212880\\
        32 & 19.719310 & 1.004036 & 0.455873 & 0.044853\\
        \bottomrule
    \end{tabular}
    \caption{Endpoint cumulants and normalized correlators from~\eqref{eq:endprofile}. Times are in units of $\beta$ and $C_\Delta(0)=1$.}
    \label{tab:endprofile}
\end{table}

\subsection{Endpoint moments at large \texorpdfstring{$\Delta$}{Delta}}
    For $n=\Delta-1$, momenta $k=O(\sqrt n)$ dominate. At fixed $x=k^2/n$, Stirling's expansion gives $\log[\Gamma(n+\ii\lambda)\Gamma(n-\ii\lambda)/\Gamma(n)^2]=-x+\sum_{j=1}^3 L_j(x)/n^j+O(n^{-4})$, where
\begin{align}
    L_1(x)&=1-x/2+x^2/6,\qquad
    L_2(x)=1/2-x/2+x^2/4-x^3/15,\nonumber\\
    L_3(x)&=1/3-x/2+11x^2/30-x^3/6+x^4/28 .
\end{align}
    With $k^2\dd k$ the leading weight is $x^{1/2}e^{-x}\dd x$. Expanding the normalized moments with $\langle x^j\rangle=\Gamma(j+3/2)/\Gamma(3/2)$ gives
\begin{align}
    \langle k^2\rangle_n&=3n/2+1/2-1/(2n)+O(n^{-3}),\nonumber\\
    \operatorname{Var}_n(k^2)&=3n^2/2+9n/4-1/4-1/(2n)+O(n^{-2}).
\end{align}
    The $n^{-2}$ term in the mean cancels. For real $\lambda$, Euler's product bounds the gamma ratio by $C\exp[-c\min(\lambda^2/n,|\lambda|)]$ with $c>0$, so the tail $x>(\log n)^2$ contributes less than any inverse power of $n$. Substitution in \eqref{eq:exactend}~and~\eqref{eq:endkurt} with $d=1/\Delta$ gives
\begin{equation}
    \frac{K_\Delta(1)}{2\pi^2}=1-d^2-d^3-d^4+O(d^5),\qquad
    R_\Delta(1)=1+4d^2+4d^3+8d^4+O(d^5).
    \label{eq:endboth}
\end{equation}
    At $\Delta=32,64,128$, we find $\Delta^4[R_\Delta(1)-F(K_\Delta(1))]=8.568,8.276,8.136$, respectively, consistent with~\eqref{eq:endresidual}.

\subsection{Response to the axion source} \label{app:response}
    To locate the zero of $X_\Delta$ we need a uniform estimate of $K_\Delta$ for $b=1-a=O(\Delta^{-2})$. Near $b=0$ the midpoint saddle has $u_a'(0)=-2a/(2-a)^2\ne0$ and positive planar Jacobi factors. In orthonormal coordinate planes the curvature operator is diagonal, with eigenvalues $-1+3b/r^4$ (time--radial), $-1-b/r^4$ (time--planar and radial--planar) and $-f_a/r^2$ (planar--planar). For $0\le b<1/3$ all are nonpositive throughout the Euclidean exterior. This excludes conjugate points on the midpoint geodesic at finite cutoff. For $U=a+q^2$ the planar Jacobi integral is
\begin{equation}
    I(U,b)=\int_\gamma\frac{\dd s}{r^2}
    =\frac{1}{\sqrt b}\left(\frac{\pi}{2}-\arctan\frac{U}{2\sqrt b}\right)
    \quad (b>0).
\end{equation}
    On the branch through $U=0$, $I\to2/U$ as $b\to0^+$ for fixed $U>0$. Removing cutoff factors from the Euclidean continuation of the determinant in App.~\ref{app:ray} gives $|u_a'(q)|I^3$. For the sphere and its de Sitter continuation (see~\cite[sec.~4.2 and app.~B]{Chapman:2022mqd}). Combining the inverse square root with $m=\Delta-2+O(\Delta^{-1})$ gives $\mathcal F=2\ell_a-\frac12\log|u_a'|-\frac32\log I$ up to a $u$-independent constant. At fixed $b$,
\begin{equation}
    \mathcal F_U=-\frac{U}{U^2+4b}-\frac{1}{2U}
    +\frac{3}{(U^2+4b)I}
    =-\frac{32b^2}{15U^5}+O(b^3)\qquad (U\ \hbox{near }1).
    \label{eq:jaccancel}
\end{equation}
    Inserting $I=2/U-8b/(3U^3)+32b^2/(5U^5)+O(b^3)$ cancels the constant and linear terms. Thus $K_1^{\rm fl}(1-b)=O(b^2)$ in~\eqref{eq:midzeroK}.

\paragraph{Uniformity at the endpoint.}
    For~\eqref{eq:responsebound} we use the radial Wronskian and notation of App.~\ref{app:wavefold}, where $u=\omega/\nu$ denotes the scaled frequency $\zeta$ of Subsec.~\ref{sec:pl}. At fixed $u$ and $p=k/\nu$ we divide \eqref{eq:bridgeestimate} by $2\nu r_0^{2\nu}$ before varying $b$. The identity
\begin{equation}
    Q-1=\frac{p^2-u^2}{z}+u^2\frac{2dz+b}{zD}
\end{equation}
    on the shifted line bounds the changes in $Q$, $Q'$ and $Q''$ from $b=0$ by $O(|b|M)$, where $\rho=\cosh 2t$, $P=u^2+p^2$ and $M=P/\rho^2+|u^2-p^2|/\rho$. In a small complex disk about $b=0$, $\sqrt Q$ stays in a sector with positive real part and $V=O(\rho^{-1})$ uniformly. Since $M\le2P/\rho$,
\begin{equation}
    |J_b-J_0|\lesssim |b|\int_{\mathbb R}\frac{M\,\dd t}{\sqrt{1+M}}
    \lesssim |b|\min(P,\sqrt P),
\end{equation}
    where $J_b$ denotes $J$ at source $a=1-b$. Combining this with~\eqref{eq:wavefrequencytail} at $b=0$ gives $\Re J_b\gtrsim\min(P,\sqrt P)$ on a smaller disk. Cauchy's estimate then controls the moment tails, the remainder in~\eqref{eq:bridgeestimate} and their first derivatives with respect to $b$. Near $u=p=0$, $Q-1=O((|u|^2+|p|^2)/\rho)$ through two $t$ derivatives, so the bound holds uniformly in a fixed complex neighbourhood of $u=p=0$. The relative error is analytic and even in each variable. Normalization cancels the constant term, leaving $O(P/\nu)$. Set $A_2=W''(0)$, $A_4=W^{(4)}(0)$, $I_0=I(a,b)$ and $I_1=I_U(a,b)$. By~\eqref{eq:wavephase}, $J$ through fourth order is
\begin{equation}
    \tfrac12(A_2u^2+I_0p^2)+A_4u^4/24+I_1u^2p^2/2
 +C_4(b)p^4 .
\end{equation}
    The $p^4$ term cancels in the normalized Gaussian average of $u^2$. Rescaling $u,p$ by $\nu^{-1/2}$ and integrating with the three-dimensional momentum measure gives
\begin{equation}
    \nu\langle u^2\rangle
    =\frac{1}{A_2}-\frac{1}{\nu}
    \left(\frac{A_4}{2A_2^3}+\frac{3I_1}{A_2^2 I_0}\right)
    +O(\nu^{-2}).
    \label{eq:gaussmoment}
\end{equation}
    A polynomial times a Gaussian bounds the rescaled sixth-order and squared quartic terms uniformly at order $\nu^{-2}$. The leading normalization stays nonzero. Substitution in $H_\Delta=\beta^2\nu^2\langle u^2\rangle/(2\pi^2\Delta)$ gives
\begin{equation}
    C(b)=-\frac{3}{2a}-\frac{2b}{a^3}+\frac{3}{a^2 I_0},
\end{equation}
    in agreement with~\eqref{eq:jaccancel}. Since $\mathcal E_\Delta$ is holomorphic and uniformly $O(\Delta^{-2})$ on the disk, Cauchy's estimate gives~\eqref{eq:responsebound}.

\paragraph{Real-time zeros near the endpoint.}
    For fixed $\Delta$ large enough for \eqref{eq:bridgeestimate}, write $F_b(T)=G_{LR}(T)/G_{LR}(0)$ at $a=1-b$. After removing the common prefactor, the bound on $\Re J_b$ and Cauchy's estimate give an integrable majorant for the density and its $b$ derivative. Since the normalization is positive at $b=0$ and $|\cos(\nu uT)|\le1$ for real $T$\footnote{Here \(\sup\) stands for supremum, meaning the least upper bound. },
\begin{equation}
    \sup_{T\in\mathbb R}|F_b(T)-F_0(T)|=O_\Delta(b).
\end{equation}
    For any finite $T_0$,~\eqref{eq:positiveendpoint} gives $F_0(T)\ge F_0(T_0)>0$ on $|T|\le T_0$. Thus $F_b$ stays positive on this interval for sufficiently small $b$ at fixed $\Delta,T_0$.

\paragraph{Slope and endpoint correction.}
    For an independent check let $v$ now denote the thermal frequency $\beta\omega/(2\pi)$, so $\omega=(1+b)v$. Differentiating the normalized second moment at fixed $v,k$ gives\footnote{The covariance of two quantities $X$ and $Y$ is defined
as $\operatorname{Cov}(X,Y)=\langle XY\rangle
-\langle X\rangle\langle Y\rangle$, where the averages are taken
with respect to the same normalized weight.}
\begin{align}
    \left.\partial_b\frac{K_\Delta(1-b)}{2\pi^2}\right|_{0}
    &=\frac{2}{\Delta}\operatorname{Cov}_{0}\!\left(v^2,
    -2\left.\partial_b\log|A_{1-b}((1+b)v,k)|\right|_0\right).
    \label{eq:endpointslope}
\end{align}
    Extrapolation to $b=0$ gives $0.996738$, $0.999101$ and $0.999768$ at $\Delta=16$, $32$, $64$, respectively. Increasing the numerical resolution changes each slope by
at most $8\times10^{-6}$. With $w=|A_1(v,k)/A_{1-b}((1+b)v,k)|^2$, the corrected estimate~\eqref{eq:cal} becomes
\begin{equation}
    \Delta^2 \widetilde X_\Delta
    =\Delta^2\,
    \frac{\big\langle(v^2-\langle v^2\rangle_0)(w-1)\big\rangle_0}
    {\langle v^2 w\rangle_0}.
    \label{eq:pairedcal}
\end{equation}
    Here $\langle\cdot\rangle_0$ uses the exact density at $a=1$. At $\Delta=64$ and $\xi=1$, $\Delta^2\widetilde X_\Delta-1=5.35\times10^{-6}$. This residual changes by less than $10^{-8}$ under radial refinement and by less than $5\times10^{-11}$ when we vary the spectral resolution or integration limits. Tables~\ref{tab:axres} and~\ref{tab:calibration} locate the zero of $X_\Delta$ and compare the two estimates at $a=0.95$.
\begin{table}[!htb]\centering
    \begin{tabular}{lrrrrr}
        \toprule
        $\Delta$ & 4 & 8 & 16 & 24 & 32\\
        \midrule
        $a_*(\Delta)$ & .919106 & .982195 & .995835 & .998189 & .998992\\
        $\Delta^2[1-a_*(\Delta)]$ & 1.2943 & 1.1395 & 1.0663 & 1.0434 & 1.0322\\
        \bottomrule
    \end{tabular}
    \caption{Zero $a_*$ of $X_\Delta$. Its scaled distance from $a=1$ tends to unity as $\Delta\to\infty$.}
    \label{tab:axres}
\end{table}
\begin{table}[!htb]\centering
    \begin{tabular}{rrrrr}\toprule
        $\Delta$ & $\Delta K_\Delta$ & $C_\Delta(0.05)$ & $X_\Delta$ & $\widetilde X_\Delta$\\\midrule
        4  & 76.36562  & 0.90935244 & $-0.03393$ & 0.05262\\
        8  & 163.21051 & 0.81605718 & 0.03245    & 0.04974\\
        16 & 330.96309 & 0.66213385 & 0.04573    & 0.04971\\\bottomrule
    \end{tabular}
    \caption{Energy-gap variance, normalized correlator at $T=0.05\beta$ and inferred squared times at $a=0.95$. The geometric value is $(2T_c/\beta)^2=0.05000$.}
    \label{tab:calibration}
\end{table}

\section{Scalar spectral density and real-time zeros} \label{app:matsubara}
    We compute the finite-mass zeros by integrating over real frequencies. To derive their large-mass spacing, we continue the thermal density to complex frequency using a radial Wronskian.

\subsection{Radial flux and the local spectral measure} \label{app:flux}
    Set $L=1$ in~\eqref{eq:probeaction} and use standard quantization ($\Delta>2$). With $v=t+r_{\rm tort}$, $r_{\rm tort}'=1/f_a$ and $r_{\rm tort}(\infty)=0$, write $\varphi=e^{-\ii\omega v+\ii\mathbf k\cdot\mathbf x}Y(r)$, $k=|\mathbf k|$. Regularity at the future horizon selects the retarded mode~\cite{Son:2002sd}. For unit horizon amplitude,
\begin{align}
    f_aY''+(f_a'+3f_a/r-2\ii\omega)Y'
    -\left[\Delta(\Delta-4)+3\ii\omega/r+k^2/r^2\right]Y&=0,\nonumber\\
    Y(1)=1,\qquad Y'(1)&=
    \frac{\Delta(\Delta-4)+3\ii\omega+k^2}{4-2a-2\ii\omega}.
\end{align}
    The source is $A=\lim_{r\to\infty}r^{4-\Delta}Y$. For real $\omega$, $\Phi=e^{-\ii\omega r_{\rm tort}}Y$ carries the outward flux
\begin{equation}
    \mathcal J=r^3 f_a\,\mathrm{Im}(\Phi^*\Phi')
    =r^3\!\left[f_a\,\mathrm{Im}(Y^*Y')-\omega |Y|^2\right],
    \qquad \mathcal J' =0,\qquad \mathcal J(1)=-\omega .
    \label{eq:scalarflux}
\end{equation}
    For real $\omega,k$ the local terms in $\Phi$, including logarithms, are real multiples of $A$. Only the cross term between $A r^{\Delta-4}$ and $V r^{-\Delta}$ survives, giving $\mathcal J=-(2\Delta-4)\Im(A^*V)$. With $G_R(t)=-\ii\theta(t)\langle[\mathcal O(t),\mathcal O(0)]\rangle$, $G_R=-(2\Delta-4)V/A$ up to real contact terms. For unit boundary source,
\begin{equation}
    \rho(\omega,k)=-2\,\mathrm{Im}\,G_R(\omega,k)
    =-\frac{2\mathcal J}{|A|^2}
    =\frac{2\omega}{|A(\omega,k)|^2},\qquad \omega>0.
    \label{eq:scalardensity}
\end{equation}
    At $\Delta=4$ the constant mode at $\omega=k=0$ gives $\lim_{\omega\to0^+}\rho(\omega,0)/(2\omega)=1$. For $\Delta\ge4$ a regular source-free static mode would require $\int_1^\infty\dd r\,[r^3 f_a|\Phi'|^2+(r k^2+r^3 M^2)|\Phi|^2]=0$. Positivity and the boundary condition force $\Phi=0$.

    For $a>0$ the same radial equation holds on a hyperbolic AdS$_5$ black hole~\cite{Bhatta:2023qcl} at $k^2=a(\lambda^2+1)$ in the units of~\eqref{axmetric}. The flat measure $k^2\dd k/(2\pi^2)$ in~\eqref{eq:discmoment} also samples $k<\sqrt a$, below the continuous hyperbolic spectrum. With $z=r^2$ and $P=z(z-1)(z+b)$, the equation for $\Phi$ reads
\begin{equation}
    \frac{\dd}{\dd z}\!\left(P\frac{\dd\Phi}{\dd z}\right)
    +\frac14\left[\frac{\omega^2z^2}{(z-1)(z+b)}-k^2-M^2z\right]\Phi=0 .
\end{equation}
    At $a=1/2$ the singularities $0,1,-1/2,\infty$ are regular, making $A$ a Heun connection coefficient~\cite{Dodelson:2022yvn, Jia:2024zes}. Quasinormal-mode products encode the spectrum at fixed $k$~\cite{Dodelson:2023vrw}. On the undeformed brane the near-null bounce is exponentially suppressed at high frequency~\cite{Afkhami-Jeddi:2025wra, Giombi:2026kdz}.

\subsection{A subtracted Euclidean dispersion relation} \label{app:dispersion}
    To check the flux at $\Delta=4$ and fixed $k$, we use six Euclidean modes. For $\nu_j=2\pi j/\beta$ and $z_j=\nu_j^2$, $j\ge0$, write $G_E(\nu_j,k)=\int_0^\beta\dd u\,e^{\ii\nu_j u}G_E(u,k)$ (see~\cite{Arnaudo:2026der} for $a=0$). At cutoff $R$ the bare response is $P_R(z_j)=-R^3h_j(R)$, where $h_j=f_a\phi_j'/\phi_j$ satisfies the Riccati equation~\cite{Papadimitriou:2013jca}
\begin{equation}
    f_a h'_j=z_j+f_a k^2/r^2-h_j^2-3f_a h_j/r,\qquad h_j(1)=\nu_j .
\end{equation}
    The regular solution $\phi_j\propto(r-1)^{j/2}$ fixes $h_j(1)$. At $\Delta=d=4$ scalar counterterms contain at most four boundary derivatives~\cite[sec.~5.1]{deHaro:2000vlm} and are at most quadratic in $z$. Following~\cite[sec.~3]{Gulotta:2010cu}, we use $c_j=1/\prod_{l\ne j}(z_l-z_j)$, $j=0,\ldots,5$, to cancel polynomials through degree four. The kernel in~\eqref{eq:cftkms} transforms to
\begin{equation}
    \int_0^\beta \dd u\,e^{\ii\nu_j u}
    \frac{\cosh[(u-\beta/2)\omega]}{\sinh(\beta\omega/2)}
    =\frac{2\omega}{\omega^2+z_j}.
\end{equation}
    With all six modes regulated together, $\sum_j c_j/(s+z_j)=1/\prod_j(s+z_j)$~and~\eqref{eq:scalardensity} give
\begin{equation}
    \mathcal D(k)\equiv\lim_{R\to\infty}\sum_{j=0}^5 c_j P_R(z_j)
    =\frac{2}{\pi}\int_0^\infty
    \frac{\omega^2\,\dd\omega}
    {|A(\omega,k)|^2\prod_{j=0}^5(\omega^2+z_j)} .
    \label{eq:cftmatsu}
\end{equation}
    The $j=0$ factor cancels $\omega^2$. At large $\omega$ the $\omega^{-11}$ kernel and $\rho\sim\omega^4$ give an $\omega^{-7}$ tail.

    To avoid numerical cancellation we evolve the divided differences $\mathsf P_{ij}=r^3 h[z_i,\ldots,z_j]$ for $i\le j$. Let $Z$ be upper bidiagonal with diagonal $z_j$ and unit superdiagonal. For $g(z)=\sqrt z$ the product rule gives
\begin{equation}
    f_a\mathsf P'=r^3 Z+r f_a k^2\mathbf1-\mathsf P^2/r^3,
    \qquad \mathsf P_{ij}(1)=g[z_i,\ldots,z_j]
    \quad (i\le j).
    \label{eq:dividedflow}
\end{equation}
    The sign in $P_R$ cancels the factor $(-1)^5$ relating $c_j$ to standard divided differences. Thus $\mathsf P_{05}(R)=\sum_j c_jP_R(z_j)$. After linear extrapolation in $R^{-2}$, the maximum relative discrepancy with the flux integral is $1.9\times10^{-11}$ before normalization or momentum integration (Table~\ref{tab:matsubara}).
\begin{table}[!htb]\centering
    \begin{tabular}{rrrr}
        \toprule
        $a$ & $k$ & $\mathcal D_{\rm E}(k)$ & $|\mathcal D_{\rm E}/\mathcal D_{\rm L}-1|$\\
        \midrule
        0.50 & 1 & $2.2701371412\times10^{-6}$ & $6.4\times10^{-12}$\\
        0.95 & 1 & $3.5081907614\times10^{-5}$ & $3.9\times10^{-12}$\\
        0.65 & 0 & $6.6043459228\times10^{-6}$ & $4.9\times10^{-12}$\\
        0.65 & 4 & $3.0656605173\times10^{-7}$ & $1.9\times10^{-11}$\\
        \bottomrule
    \end{tabular}
    \caption{Subtracted response at $\Delta=4$ from six Euclidean modes (E) and the Lorentzian flux (L).}
    \label{tab:matsubara}
\end{table}

\subsection{Radial evolution in Schwarzschild time} \label{app:radialcheck}
    For $\omega>0$ the flux excludes zeros of $\Phi$ at finite $r>1$. Setting $L=\log|\Phi|$ and $h=f_a\Phi'/\Phi$ in~\eqref{eq:scalarflux} fixes $\Im h=-\omega r^{-3}e^{-2L}$. Then $\eta=\Re h$ and $L$ obey
\begin{align}
    \eta' &= M^2+\frac{k^2}{r^2}-\frac{3\eta}{r}
    -\frac{\eta^2+\omega^2(1-r^{-6}e^{-4L})}{f_a},
    & L'&=\frac{\eta}{f_a}.
    \label{eq:realflow}
\end{align}
    With $s=r-1$ and $f_1=f_a'(1)$, the ingoing boundary condition gives
    $h=-\ii\omega+h_1s+O(s^2)$ and $L=s\Re h_1/f_1+O(s^2)$, where
    $h_1=(M^2+k^2+3\ii\omega)/(1-2\ii\omega/f_1)$.
    We integrate~\eqref{eq:realflow} from the horizon towards the
    boundary and read off $\log|A|$ from the large-$r$ limit of
    $L-(\Delta-4)\log r$. As an independent check, we obtain the
    same amplitude from $r^{4-\Delta}Y$ in ingoing coordinates.

    At $\Delta=32$ the two calculations of the spectral density agree
    to a relative accuracy of $10^{-9}$ for the modes tested at $a=0.65$
    and $a=1$. Table~\ref{tab:radialcheck} compares the integrated
    observables. The values of $K_\Delta$ in Table~\ref{tab:axwave}
    change by less than $5\times10^{-6}$ under refinement.
\begin{table}[!htb]\centering
    \begin{tabular}{lrrr}
        \toprule
        Coordinates & $K_{32}$ & $R_{32}$ & $T_1/\beta$\\
        \midrule
        Schwarzschild & 29.83415987 & $-1.79457023$ & 0.133807084\\
        Ingoing       & 29.83415987 & $-1.79457023$ & 0.133807085\\
        \bottomrule
    \end{tabular}
    \caption{Midpoint curvature, normalized fourth cumulant and first
    zero at $a=0.65$ and $\Delta=32$, computed independently in
    Schwarzschild and ingoing coordinates.}
    \label{tab:radialcheck}
\end{table}

\subsection{Locating the real-time zeros} \label{app:rootcheck}
    For $x=T/\beta$ and $Q=\beta\omega$, the finite spectral
    approximation to~\eqref{eq:axwave} takes the form
\begin{equation}
    C_\Delta(x)=\sum_\ell p_\ell\cos(Q_\ell x),\qquad
    p_\ell>0,\qquad \sum_\ell p_\ell=1 .
\end{equation}
    We denote averages with these weights by $\langle\cdot\rangle_B$
    and locate the positive zeros $x_i=T_i/\beta$ by following the
    sign changes of the sum from $x=0$.

\paragraph{Zero count.}
    The bound $|C_\Delta^{(4)}|\le\langle Q^4\rangle_B$ controls the
    Taylor remainders of $C_\Delta$ and $C_\Delta'$.
    At $a=1/2$ these bounds isolate exactly two monotone crossings
    of each finite sum on $[0,x_2+10^{-4}]$. Extending this count
    to the continuum would require bounds on the spectral tails.
    At $\Delta=32$ the midpoint moments $\mu_{2j}=\langle Q^{2j}\rangle_B$
    also give an independent bound on $x_1$ through
\begin{equation}
    P_{2n+1}(x)\le C_\Delta(x)\le P_{2n}(x),\qquad
    P_N(x)=\sum_{j=0}^{N}\frac{(-1)^j\mu_{2j}x^{2j}}{(2j)!}.
    \label{eq:momentbounds}
\end{equation}
    The polynomial $P_{23}$ has positive Bernstein coefficients
    on $0\le z=(x/0.0944059)^2\le1$, while $P_{24}(0.0944061)<0$.
    Hence $0.0944059<x_1<0.0944061$.

\paragraph{Convergence of the spacing.}
    At $a=1/2$ the spacing $s=x_2-x_1$ converges at fourth order
    under radial refinement. The relative difference between the
    ingoing and Schwarzschild results is below $4.1\times10^{-7}$
    (Table~\ref{tab:spacingconvergence}).
\begin{table}[!htb]
    \centering
    \begin{tabular}{rccc}
        \toprule
        $\Delta$ & $|s-s_{\rm prev}|/s$ & Observed order
        & $|s_{\rm Sch}-s|/s$\\
        \midrule
        16 & $3.90\times10^{-10}$ & 3.999 & $5.89\times10^{-11}$\\
        32 & $3.64\times10^{-8}$  & 3.991 & $3.33\times10^{-9}$\\
        48 & $5.52\times10^{-7}$  & 3.985 & $5.97\times10^{-8}$\\
        64 & $4.64\times10^{-6}$  & 3.982 & $4.02\times10^{-7}$\\
        \bottomrule
    \end{tabular}
    \caption{Convergence of the spacing between the first two zeros at
    $a=1/2$. We compare the final ingoing result $s$ with the previous
    estimate $s_{\rm prev}$ and the independent Schwarzschild result
    $s_{\rm Sch}$. Both relative differences are normalized by $s$.}
    \label{tab:spacingconvergence}
\end{table}

\paragraph{Comparison with the fold at $a=1/2$.}
    At $\Delta=32$ the real axis and the complex saddle contour
    in~\eqref{eq:geointegral} both give $T_1^{\rm geo}/\beta=0.09375431$.
    To compare the first wave zero with the fold time, we fit
    $x_1=x_0+p_1m^{-2/3}+p_2/m$. The extrapolated value $x_0=0.05166$
    lies slightly below $T_f/\beta=0.051887$. Varying the lower
    limit of the fit gives $0.05158\le x_0\le0.05175$. This variation
    exceeds the largest change in $x_1$ under spectral refinement
    ($5.2\times10^{-6}$).

    At $\Delta=16$ the first three extrema for $x>0$ precede $T_c/\beta=0.353553$. At $x=0.13382,0.20372,0.26870$ we find $C_\Delta=-5.0074\times10^{-3},\,1.0376\times10^{-4},\,-2.150\times10^{-6}$, respectively.

\paragraph{The shallowest crossing.}
    The second zero at $a=0.65$ and $\Delta=48$ is particularly
    sensitive to small changes in the correlator because
    $|C'_\Delta(x_2)|\simeq9.25\times10^{-7}$. The ingoing and
    Schwarzschild calculations both give $x_2=0.156791$ and
    $R_{12}^{\rm wave}=1.07324$ (Table~\ref{tab:spacing}).
    The final radial and spectral refinements shift $x_2$ by at
    most $1.1\times10^{-7}$. Extending the integration range leaves
    the quoted zero unchanged. This check probes only the added
    intervals.

\subsection{The radial Wronskian and the thermal density} \label{app:wavefold}
    At fixed $0<a<1$ the fold signal $e^{-mS_f}$, with $S_f=\log[(2-a)/(2\sqrt b)]>0$, is exponentially small. To resolve it we continue the density to complex frequency by joining two normalizable solutions around the horizon.

\paragraph{Horizon continuation.}
    From here on $u=\omega/\nu$ denotes the scaled frequency $\zeta$ of Subsec.~\ref{sec:pl}. Set $\nu=\Delta-2$, $p=k/\nu$, $d=a/2$ and $c=1-d$. In proper radial distance $\eta$,
\begin{equation}
    z=r^2=d+c\cosh 2\eta,\qquad
    f=c^2\sinh^2(2\eta)/z,\qquad B=r^{3/2}f^{1/4}.
\end{equation}
    For $\eta>0$ in the exterior, $\chi=B\Phi$ satisfies
\begin{equation}
    \chi''=(\nu^2 Q+V)\chi,\qquad
    Q=1+\frac{p^2}{z}-\frac{u^2}{f},\qquad V=\frac{B''}{B}-4 .
    \label{eq:radialbridge}
\end{equation}
    We join $\chi_R\sim e^{-\nu\eta}$ at $+\infty$ to $\chi_L(\eta)=\chi_R(-\eta)$ above $\eta=0$. For $a>0$, $z\ne0$ throughout $|\Im\eta|\le\pi/4$. A half-turn in $\eta$ encircles the horizon once in $z$ (see also~\cite{Glorioso:2018mmw,Jana:2020vyx}).

    For real $\omega\ne0$ write $\chi_R=C_-\chi_-+C_+\chi_+$, where $\chi_\mp$ are $B$ times the unit ingoing and outgoing modes. With $[L,R]=LR'-L'R$, $[\chi_-,\chi_+]=2\ii\omega$. Since $r\sim r_0e^\eta$ with $r_0=\sqrt{c/2}$, the growing coefficients of $\chi_\mp$ are $r_0^\nu A(\pm\omega,k)$. Wronskians with $\chi_R$ give $C_-C_+=\nu^2r_0^{2\nu}A(\omega,k)A(-\omega,k)/\omega^2$. Near the tip $\chi_\mp$ are $\eta^{1/2\mp\ii\omega/(2c)}$ times even regular functions. Continuing $\chi_L$ to the right multiplies $C_\mp$ by $-\ii e^{\mp\beta\omega/2}$. Thus $B(\omega,k)$ in~\eqref{eq:axwave} equals $k^2\mathcal B_\nu(u,p)$ with
\begin{equation}
    \mathcal B_\nu(u,p)
    =\frac{\omega}{\sinh(\beta\omega/2)A(\omega,k)A(-\omega,k)}
    =-\frac{4\nu^2 r_0^{2\nu}}{[\chi_L,\chi_R]} .
    \label{eq:waveregularized}
\end{equation}
    Wherever the Wronskian is nonzero, the density extends through $\omega=0$ and the apparent singularities of the horizon basis.

\paragraph{Uniform radial estimate.}
    On $\eta=t+\ii\pi/4$ set $y=c\sinh 2t$, $D=c^2+y^2$. Then $z=d+\ii y$, $Q=1+p^2/z+u^2z/D$ and $V=O(\operatorname{sech}2t)$. For $\Re Q>0$ choose $\Re\sqrt Q>0$. Under the error bound below,
\begin{equation}
    J(u,p)=\int_{\mathbb R}(\sqrt Q-1)\,\dd t,\qquad
    \mathcal B_\nu(u,p)=2\nu r_0^{2\nu}e^{-\nu J(u,p)}
    [1+O(\nu^{-1})] .
    \label{eq:bridgeestimate}
\end{equation}
    Set $\dd\sigma=\sqrt Q\,\dd t$ and $Y=Q^{1/4}\chi$. Then
\begin{equation}
 Y_{\sigma\sigma}=(\nu^2+E)Y,\qquad
 E=\frac{V}{Q}+\frac{Q''}{4Q^2}-\frac{5(Q')^2}{16Q^3}.
\end{equation}
    Removing the decaying exponentials gives the Volterra kernel $(1-e^{-2\nu(\sigma_>-\sigma_<)})/(2\nu)$, ordered by $t$ and bounded by $1/\nu$. If $\int|E|\,|\dd\sigma|\le C$, iteration bounds the relative error by $e^{C/\nu}-1$. Differentiation gives the same order for $\nu^{-1}\partial_\sigma Y$. Matching at $t=0$ cancels the phases from the contour shift and yields $[\chi_L,\chi_R]=-2\nu e^{\nu J}[1+O(\nu^{-1})]\ne0$ for large $\nu$. For real $u,p$ set $\rho=\cosh 2t$ and $M=(u^2+p^2)/\rho^2+|u^2-p^2|/\rho$. Then $\Re Q\ge1$ and
\begin{equation}
    |Q|\asymp1+M,\quad |Q'|+|Q''|\lesssim M,\quad
    \int |E|\,|\dd\sigma|
    \lesssim\int_{\mathbb R}\left[
    \frac{\rho^{-1}}{\sqrt{1+M}}+\frac{M}{(1+M)^{3/2}}\right]\dd t=O(1).
\end{equation}
    Here $\Re Q-1=d(p^2/|z|^2+u^2/D)$ controls the last term of $\Im Q=y[(u^2-p^2)/D-bp^2/(D|z|^2)]$. For $|t|>1$, $|M'|\asymp M$ if $M>0$. The bounds are locally uniform for $0<a\le1$. On compact sets of complex $u$ with $\Re Q(u,0)\ge\epsilon>0$, $|Q|\asymp1+p^2/\rho$ and $|Q'|+|Q''|\lesssim(1+p^2)/\rho$. Taking $M=(1+p^2)/\rho$ gives the same integral bound. The Volterra remainder is holomorphic in $u$ uniformly for real $p$.

\paragraph{Geodesic action and prefactor.}
    For real $u$ set $U=a+u^2$, $H^2=U^2/4+b$ and $w=y+\ii u^2/2$. Then $z=U/2+\ii w$ and $D+u^2z=H^2+w^2$. After differentiation at $p=0$ we shift $w$ to the real axis without crossing $\ii U/2$ or $\pm\ii H$, obtaining
\begin{align}
    J_{uu}(u,0)&=\frac12\int_{\mathbb R}
    \frac{U/2+\ii w}{(H^2+w^2)^{3/2}}\,\dd w
    =\frac{2U}{U^2+4b}=W''(u),\nonumber\\
    2\partial_{p^2}J(u,0)&=\frac12\int_{\mathbb R}
    \frac{\dd w}{(U/2+\ii w)\sqrt{H^2+w^2}}=I(U,b).
    \label{eq:wavephase}
\end{align}
    Setting $w=H\sinh\theta$ gives $I$ in App.~\ref{app:response}. Evenness and $J(0,0)=0$ imply $J(u,0)=W(u)$. Both identities extend by analyticity.

    For $u>0$ the exterior WKB action~\cite{Festuccia:2005pi,Festuccia:2008zx} is
\begin{equation}
    Z(u,p)=\lim_{R\to\infty}\left[
    \int_{r_t}^{R}\frac{\sqrt{f(1+p^2/r^2)-u^2}}{f}\,\dd r-\log R\right],
\end{equation}
    where $r_t$ is the exterior turn. Differentiation gives $2Z_u(u,0)=-u_a(u)$ and $4\partial_{p^2}Z(u,0)=I$, hence $2[Z(u,0)-Z(0,0)]+\beta u/2=W(u)$. For large timelike momentum at fixed $\Delta$ (see~\cite{Jia:2026ryl}).

\subsection{The wave contour through the fold} \label{app:wavecontour}
    For fixed $0<a\le2/3$, we prove~\eqref{eq:spacingseries} by showing
    that the radial correction shifts the zeros by only $O(m^{-2})$.

\paragraph{Momentum localization.}
    Set $A_f=\sqrt a$ and $u=x-\ii v$. The deformation uses two rectangles,
\begin{equation}
    (|x|,|v|)\le A_f(4/5,1/2)
    \qquad\text{or}\qquad (|x|,|v|)\le A_f(2/5,1),
    \label{eq:waveboxes}
\end{equation}
    with componentwise bounds. Since $D=|z|^2+b$ and
    $|u|^2\le29a/25<2\sqrt b\le D/|z|$, $\Re Q$ stays uniformly positive.
    Thus the Wronskian is nonzero for large $\nu$ (App.~\ref{app:wavefold}).

    To localize at $p=0$ we show $\Re[1/(z\sqrt Q)]>0$.
    For $|y|\le d$, $|\arg z|\le\pi/4$ and $|\arg\sqrt Q|<\pi/4$
    suffice. Otherwise $\Im(z\sqrt Q)$ has the sign of $y$, so we
    need $\Im(z^2Q)/y>0$. With $r=d^2/y^2$ and $c\ge2d$,
\begin{equation}
    \frac{\Im(z^2Q)}{y}
    =a+p^2+\frac{\Im(u^2 z^3)}{yD}
    \ge a+p^2-|u|^2\,\frac{(1+r)^{3/2}}{1+4r}.
\end{equation}
    The fraction decreases on $[0,1]$, proving positivity for
    $|u|^2\le89a/100$ or $r\ge1/9$. Otherwise, completing the square
    in $v$ gives the lower bound
\begin{equation}
    a+p^2-x^2\frac{(1+r)^3}{(1-3r)(1+c^2/y^2)}>0,
\end{equation}
    since $x^2\le4a/25$ in the narrower rectangle. The bounds persist on slightly larger rectangles.

    On $|t|\le1$, $p/(z\sqrt Q)\to z^{-1/2}$ uniformly as $p\to\infty$.
    Thus $\partial_{p^2}\Re J=\frac12\int\Re[1/(z\sqrt Q)]\,\dd t\ge C/(1+p)$
    and $\Re[J(u,p)-J(u,0)]\ge C'\min(p^2,p)$. The momentum integral
    is holomorphic in $u$ and localizes at $p=O(\nu^{-1/2})$.
    At $p=l/\sqrt\nu$ the quartic term in $\nu J$ contributes
    $O(\nu^{-1})$ under the Gaussian.

    For $q=\omega/m$, $u=mq/\nu$ maps the corresponding rectangles
    into~\eqref{eq:waveboxes}. Since $m/\nu=\sqrt{1-4/\nu^2}$,
    $\nu W(u)=mW(q)+O(m^{-1})$. Three-dimensional Gaussian integration
    using~\eqref{eq:bridgeestimate} and~\eqref{eq:wavephase} gives
    the exact Fourier measure $D_m(q)\dd q$ in the form
\begin{equation}
    \frac{e^{mW(q)}D_m(q)}{N_m}=h(q)+\frac{r_m(q)}{m},\qquad
    h=I^{-3/2},\qquad \sup |r_m|\le C .
    \label{eq:wavefoldcondition}
\end{equation}
    Here $r_m$ is holomorphic near both rectangles. In the normalization
    of~\eqref{eq:cftkms}, $D_m=m\int_0^\infty k^2\mathcal B_\nu\,\dd k/(4\pi^3)$
    and $N_m=2m\nu^{5/2}r_0^{2\nu}/(2\pi)^{5/2}$.

\paragraph{Contour deformation.}
    For real $u,p$ and $0<a\le1$, $Q(-t)=\overline{Q(t)}$ makes $J$ real.
    Since $|z|^2\le D$,
    $\Re\sqrt Q\ge\sqrt{\Re Q}\ge\sqrt{1+K\operatorname{sech}^2 2t}$
    with $K=d(u^2+p^2)/c^2$. The chord bound and
    $\int_{\mathbb R}\operatorname{sech}^2 2t\,\dd t=1$ give
\begin{equation}
    J(u,p)\ge\sqrt{1+d(u^2+p^2)/c^2}-1 .
    \label{eq:wavefrequencytail}
\end{equation}
    At $|q|=4A_f/5$ the limiting bound $\sqrt{1+32\tau/25}-1$
    exceeds $S_f=-\tfrac12\log(1-\tau)$ for $\tau=(d/c)^2\in(0,1/4]$
    by concavity of the difference and its endpoint values.
    This gap and the linear growth in~\eqref{eq:wavefrequencytail}
    keep both tails exponentially below $e^{-mS_f}$ even with the
    factor $e^{Cm^{1/3}|q|}$ for bounded complex $s=(T-T_f)/w_m$.

    From $q=\pm4A_f/5$ we descend to depth $A_f/2$, move inward to
    $\Re q=\pm2A_f/5$ and descend to depth $A_f$, joining the ends
    through $q_f=-\ii A_f$. By~\eqref{eq:horizontalcurvature}, $\Re S$
    increases horizontally away from the axis and is vertically concave.
    With the real endpoints controlled by~\eqref{eq:wavefrequencytail}
    and the fold minimizing $\Re S$ at depth $A_f$, only the inner
    corners remain. By symmetry we check $q_0=(2/5-\ii/2)A_f$.
    At $T_f$, with $v=A_f/2$,
\begin{align*}
    \Re S(q_0,T_f)-S(-\ii v,T_f)&\ge\frac{3a^2}{25(4b+a^2)},\\
    S_f-S(-\ii v,T_f)&\le\frac{a^2}{2b}
    \int_{1/2}^1(t-1/2)(1-t^2)\,\dd t=\frac{7a^2}{384b}.
\end{align*}
    Between $-\ii v$ and $q_0$ the denominators in~\eqref{eq:horizontalcurvature}
    average $4b+(x^2+3a/4)^2+ax^2\le4b+a^2$. Their reciprocals sum
    to at least $2/(4b+a^2)$, giving the first bound since
    $x^2+a-v^2\ge3a/4$. The second follows from~\eqref{eq:axreal}.
    For $a\le2/3$ the first exceeds the second, so the connecting
    segments remain exponentially suppressed for bounded $s$ at large $m$.

\paragraph{The first two wave zeros.}
    Near $q_f$ we follow the rays at $5\pi/6$ and $\pi/6$ as
    in~\eqref{eq:foldprofile}. Equation~\eqref{eq:foldcubic}
    ensures decay on the joining arcs at small fixed radius.
    Uniform convergence to the Airy profile on compact sets of complex $s$ excludes zeros away
    from the Airy roots. Rouch\'e's theorem gives one zero near each
    simple root. Reflection symmetry makes it real.

    On the Airy scale $q-q_f=O(m^{-1/3})$, Cauchy's estimate gives
    $r_m(q)=r_m(q_f)+O(q-q_f)$ uniformly. The leading correction
    from $r_m/m$ is proportional to $m^{-1}r_m(q_f)\operatorname{Ai}(-s)$.
    At the geodesic zeros $s=\alpha_n+O(m^{-1/3})$, this term and the
    variation of $r_m/m$ are both $O(m^{-4/3})$. Since the roots are
    simple, the shift in $s$ is of the same order. Multiplying by
    $w_m=\lambda_a m^{-2/3}$ yields $\delta T_n\equiv T_n^{\rm wave}-T_n^{\rm geo}=O(m^{-2})$
    for $n=1,2$. Thus the normalized spacing agrees with
    App.~\ref{app:spacing} through $c_1/m$.

    For $0\le T<T_f$ we stop at depth $v_s$ with $T_a(-v_s)=T$.
    The gap at each retained corner persists as $T$ decreases since
    its derivative with respect to $T$ is $v-v_s\le0$.
    On the translated line~\eqref{eq:horizontalcurvature} bounds the
    gap below by $C[(A_f-v_s)x^2+x^4]$. On the Gaussian scale
    $[m(A_f-v_s)]^{-1/2}$ the relative cubic error is
    $O([m(A_f-v_s)^3]^{-1/2})$. For $T_f-T\ge Lm^{-2/3}$ this is
    $O(L^{-3/4})$ by~\eqref{eq:localtimefold}. Large fixed $L$ preserves
    positivity and excludes earlier zeros outside the Airy region.

\paragraph{Numerical checks.}
    At $a=1/2$ and $\nu=14$, the density~\eqref{eq:waveregularized}
    matches the exterior flux result to relative accuracy $10^{-11}$
    for the real modes tested. At $u=-\ii/\sqrt2$, the relative
    deviations of the momentum-integrated density (normalized at $u=0$)
    from $e^{-\nu W(u)}h(u)/h(0)$ are $0.04631,0.02416,0.01234,0.00624$
    for $\nu=16,32,64,128$, respectively.

    For Table~\ref{tab:c1wave}, set $P=\chi_L'/(\nu\chi_L)$,
    where primes denote $t$ derivatives. Integrating $P-1$ and
    matching the coefficient $-[\chi_L,\chi_R]/(2\nu)$ of $e^{\nu\eta}$
    at $+\infty$ gives
\begin{equation}
    P^2+\nu^{-1}P'=Q+\nu^{-2}V,\qquad P(-\infty)=1,\qquad
    \frac{\mathcal B_\nu(u,p)}{2\nu r_0^{2\nu}}
    =\exp\!\left[-\nu\int_{\mathbb R}(P-1)\,\dd t\right].
\end{equation}
    After removing the common exponential, we integrate over
    $0\le|\xi|\le6$ on $\arg\xi=\theta=\pi/6$ and $0\le k/\sqrt\nu\le8$,
    then add the complex conjugate.

    For all three axion strengths, $0\le v\le A_f$,
    $|x|\le(A_f-v)\cot\theta$ and $\pi/7\le\theta\le\pi/6$,
\begin{equation}
    \Re Q\ge 1-\frac{d v^2}{c^2}-\frac{|x|v}{c}>0.34,\qquad
    |V|=\left|-\frac{2d}{z}+\frac{b}{z^2}+\frac{c^2}{D}\right|<25 .
\end{equation}
    Thus $\Re(\nu^2Q+V)>0$ at the masses used. Integrating
    \eqref{eq:radialbridge} against $\bar\chi$ excludes a mode decaying
    at both ends (a pole) and, on a half-line, zeros of $\chi_L$.
    At $a=1/2$, $\Delta=64$, the bounds extend to $\theta=\pi/8$,
    where both zeros agree with the Schwarzschild-time calculation
    within $2\times10^{-9}$ in $T/\beta$.

\paragraph{Sensitivity of the slope.}
    We take $\widehat c_1$ as the slope at the origin of a quintic fit
    to $Y_a(\epsilon)$. The maximum absolute shift across fit degrees
    and mass ranges defines $\delta_{\rm fit}$. For each $a$, a fit
    excluding the two largest masses predicts their $Y_a$ values
    within $3.2\times10^{-8}$. Let $\delta Y_i$ be the largest
    absolute change at mass $m_i$ under separate variations of
    resolution, integration limits and contour angle. For
    $\widehat c_1=\sum_i L_iY_i$, we obtain
    $\delta_{\rm num}=\sum_i|L_i|\delta Y_i$. Neither variation
    defines a confidence interval or bounds the omitted asymptotic terms.

\subsection{Large-mass expansion of the exact spectrum at \texorpdfstring{$a=1$}{a=1}} \label{app:exactdensity}
    The exact spectrum at $a=1$ independently tests the action and prefactor throughout $|\Im u|<1$. Using~\eqref{eq:endpointsource} to cancel the thermal denominator gives, up to normalization,
\begin{align}
    \mathcal P_\nu(u,\lambda)&=
    \prod_{\sigma,\tau=\pm1}\Gamma\!\left(
    \frac{\nu(1+\ii\sigma u)+1+\ii\tau\lambda}{2}\right),\nonumber\\
    \mathcal D_\nu(u)&=\int_0^\infty\dd k\,k^2\,
    \mathcal P_\nu(u,\sqrt{k^2-1}).
    \label{eq:endpointdensitycheck}
\end{align}
    With $D=1+u^2$ and $k=\sqrt\nu\,l$, the half-integer shift in $\log\Gamma(z+1/2)=z(\log z-1)+\tfrac12\log(2\pi)-1/(24z)+O(z^{-3})$ removes the leading power of $z$. For bounded $l$,
\begin{align}
    \mathcal P_\nu(u,\sqrt{\nu l^2-1})
    &=K_\nu e^{-\nu W_1(u)}e^{-l^2/D}
    \left[1+\frac1\nu\left(\frac{2}{3D}
    +\frac{(1-3u^2)l^4}{6D^3}\right)+O(\nu^{-2})\right],
    \nonumber\\
    W_1(u)&=2u\arctan u-\log(1+u^2),
    \label{eq:endpointamplitudeexpansion}
\end{align}
    where $K_\nu$ is independent of $u$. On a compact subset $K$ of the strip set $v_\sigma=1+\ii\sigma u$. For $p\ge0$, $\log[\mathcal P_\nu(u,\nu p)/\mathcal P_\nu(u,0)]$ has the leading term $\nu H_u(p)$ with
\begin{equation}
    H_u(p)=\frac12\sum_{\sigma,\tau=\pm1}
    \big[(v_\sigma+\ii\tau p)\log(v_\sigma+\ii\tau p)
    -v_\sigma\log v_\sigma\big].
\end{equation}
    All logarithm arguments have positive real part, so
\begin{equation}
    \partial_p\Re H_u(p)=-\frac12\sum_{\sigma=\pm1}
    \int_{-p}^{p}\frac{\Re v_\sigma\,\dd t}
    { (\Re v_\sigma)^2+(\Im v_\sigma+t)^2}<0\qquad(p>0).
\end{equation}
    The derivative is bounded above by $-c_K\min(p,1)$. Uniform Stirling estimates thus give, for large $\nu$ and $c_K,C_K>0$,
\begin{equation}
    \left|\frac{\mathcal P_\nu(u,\lambda)}{\mathcal P_\nu(u,0)}\right|
    \le C_K\exp\!\left[-c_K\min(\lambda^2/\nu,\lambda)\right],
    \qquad \lambda\ge0,\quad u\in K .
    \label{eq:endpointmomentumtail}
\end{equation}
    For $l\le\nu^{1/12}$, including $k<1$, removing $K_\nu e^{-\nu W_1}$ leaves a remainder bounded by $\nu^{-2}$ times a polynomial in $l$ times an integrable Gaussian. With~\eqref{eq:endpointmomentumtail} this permits termwise integration uniformly on $K$. The Gaussian gives $D^{3/2}$ as predicted by $I=2/D$. Using $\langle l^4\rangle=15D^2/4$ and normalizing at $u=0$ yields
\begin{equation}
    \frac{e^{\nu W_1(u)}\mathcal D_\nu(u)}
    {(1+u^2)^{3/2}\mathcal D_\nu(0)}
    =1-\frac{19u^2}{6\nu(1+u^2)}+O(\nu^{-2}).
    \label{eq:endpointamplitudecheck}
    \end{equation}
    All branches continue from $u=0$. The gamma function  arguments have positive real part throughout the strip. As $a\to1$ the fold approaches its boundary. At $u=0.4,-0.6\ii,0.3-0.65\ii$ each doubling of $\nu$ reduces the residual by a factor of $3.90$--$3.98$, consistent with $O(\nu^{-2})$.

\bibliographystyle{JHEP}
\bibliography{GeoFolds}

\end{document}